\documentclass[10pt,twocolumn,superscriptaddress,amsmath,amssymb,aps,pra]{revtex4-2}
\usepackage{amsmath}
\usepackage{wasysym}
\usepackage{graphicx}% Include figure files
\usepackage{booktabs} % Required for \midrule in tables
\usepackage{dcolumn}% Align table columns on decimal point
\usepackage{physics}
\usepackage{comment}
\usepackage[T1]{fontenc}
\usepackage{mathtools}
\usepackage[mode = text]{siunitx}
\usepackage{newtx}

\usepackage[dvipsnames]{xcolor}
\definecolor{dark-blue}{rgb}{0,0.2,0.6}
\usepackage[colorlinks,%
            pdfusetitle,%
            urlcolor=dark-blue,%
            citecolor=dark-blue,%
            linkcolor=dark-blue]{hyperref}
\usepackage{orcidlink}

\usepackage{etoolbox}
\makeatletter
\pretocmd{\NAT@open}{\begingroup\color{\@citecolor}}{}{}
\apptocmd{\NAT@close}{\endgroup}{}{}
\makeatother

\newcommand{\reffig}[1]{Fig.~\ref{Fig.#1}}
\newcommand{\refequ}[1]{Eq.~\eqref{Eq: #1}}

\newcommand{\mycite}[1]{~\cite{#1}}

\newcommand{\groundstate}{${}^1\text{S}_0$ }
\newcommand{\bluestate}{${}^1\text{P}_1$ }
\newcommand{\greenstate}{${}^3\text{P}_1$ }
\newcommand{\clockstate}{${}^3\text{P}_0$ }
\newcommand{\greentransition}{${}^1\text{S}_0$ --${}^3\text{P}_1$ }
\newcommand{\bluetransition}{${}^1\text{S}_0$ --${}^1\text{P}_1$ }
\newcommand{\asym}[2]{\smash{\raisebox{0.45ex}{$\begin{array}{@{}l@{}} \scriptscriptstyle +#1\\[-1.45ex] \scriptscriptstyle -#2\end{array}$}}}

\newcommand{\bosonYb}{${}^{174}\text{Yb}$ }
\newcommand{\fermionYb}{${}^{171}\text{Yb}$ }
\newcommand{\SUNYb}{${}^{173}\text{Yb}$ }
\newcommand{\refapp}[1]{Appendix~\ref{App: #1}}

\usepackage[todonotes={textsize=scriptsize}, commandnameprefix=ifneeded]{changes}
\definechangesauthor[name=Maxime, color=orange]{MA}
\definechangesauthor[name=Alessandro, color=blue]{AMF}

\begin{document}
\title{Experimentally informed modeling of the ytterbium \greenstate and \bluestate states polarizability}

\author{A.~\surname{Muzi~Falconi}\orcidlink{0009-0008-5242-9016}}
\email[E-mail address: ] {alessandro.muzifalconi@mpq.mpg.de}
\affiliation{Department of Physics, University of Trieste, 34127 Trieste, Italy}
\affiliation{Istituto Nazionale di Ottica del Consiglio Nazionale delle Ricerche (CNR-INO), 34149 Trieste, Italy}
\affiliation{Max Planck Institute of Quantum Optics, Hans-Kopfermann-Str. 1, Garching 85748, Germany}
\author{R.~Panza\orcidlink{0009-0008-2059-4201}}
\affiliation{Department of Physics, University of Trieste, 34127 Trieste, Italy}
\affiliation{Istituto Nazionale di Ottica del Consiglio Nazionale delle Ricerche (CNR-INO), 34149 Trieste, Italy}
\author{S.~Sbernardori}
\affiliation{Department of Physics, University of Trieste, 34127 Trieste, Italy}
\affiliation{Istituto Nazionale di Ottica del Consiglio Nazionale delle Ricerche (CNR-INO), 34149 Trieste, Italy}
\author{P.~Lunt\orcidlink{0009-0003-1101-3456}}
\affiliation{Physikalisches Institut der Universität Heidelberg, 69120 Heidelberg, Germany}
\author{F.~Barbuio}
\affiliation{Department of Physics, University of Trieste, 34127 Trieste, Italy}
\author{A.~Vardè\orcidlink{0009-0008-2059-4201}}
\affiliation{Department of Physics, University of Trieste, 34127 Trieste, Italy}
\affiliation{Istituto Nazionale di Ottica del Consiglio Nazionale delle Ricerche (CNR-INO), 34149 Trieste, Italy}
\author{R.~Forti\orcidlink{0009-0009-9463-3397}}
\affiliation{Department of Physics, University of Trieste, 34127 Trieste, Italy}
\affiliation{Elettra Sincrotrone Trieste S.C.p.A., 34149 Trieste, Italy}
\author{M.~Marinelli\orcidlink{0000-0002-1981-8182}}
\affiliation{Department of Physics, University of Trieste, 34127 Trieste, Italy}
\affiliation{Istituto Nazionale di Ottica del Consiglio Nazionale delle Ricerche (CNR-INO), 34149 Trieste, Italy}
\affiliation{Istituto Officina dei Materiali del Consiglio Nazionale delle Ricerche (CNR-IOM), 34149 Trieste, Italy}
\author{M.~Allemand\orcidlink{0009-0000-1552-7655}}
\affiliation{Department of Physics, University of Trieste, 34127 Trieste, Italy}
\affiliation{Istituto Nazionale di Ottica del Consiglio Nazionale delle Ricerche (CNR-INO), 34149 Trieste, Italy}
\author{F.~Scazza\orcidlink{0000-0001-5527-1068}}
\email[E-mail address: ] {francesco.scazza@units.it}
\affiliation{Department of Physics, University of Trieste, 34127 Trieste, Italy}
\affiliation{Istituto Nazionale di Ottica del Consiglio Nazionale delle Ricerche (CNR-INO), 34149 Trieste, Italy}

\begin{abstract}
Polarizabilities of excited electronic states are of fundamental importance in experiments based on optically trapped atoms. 
In particular, non-alkali atomic species display rich level structures where the interplay between multiple optical transitions gives rise to tunable magic or state-dependent trapping conditions, providing a core tool for quantum simulation, computing and metrology. 
However, complex level structures complicate \textit{ab initio} polarizability calculations, motivating the development of approximate models, whose parameters can be constrained by experimental measurements. 
In this work, we present an experimentally informed approach for modeling the polarizabilities of the \greenstate and \bluestate states of neutral ytterbium atoms, which are essential for optical cooling, manipulation and imaging schemes.
We adjust the coupling between the ${}^{2S+1}\text{P}_1$ states and few selected higher-lying excited states to minimize the discrepancy between predicted and measured differential polarizabilities for ${}^{174}\text{Yb}$.
We validate our approach by predicting the polarizabilities of ${}^{171}\text{Yb}$ without further tuning of any parameter, finding good agreement with literature values and new measurements across the visible and near-infrared range, also at wavelengths not used in the minimization.
We employ our model to predict magic trapping conditions, that can be achieved through angle tuning of the trapping light polarization.
Specifically, we identify the 790--850\,nm range as particularly favorable for fast single-atom imaging on the \bluetransition transition and cooling on the \mbox{\greentransition} transition.
Our approach can be extended to other electronic states and atomic species, providing reliable polarizability estimates over a broad wavelength range to guide searches for suitable trapping conditions. 
\end{abstract}

\maketitle

\section{Introduction}
The manipulation of atoms through conservative optical forces is a defining feature of atomic, molecular and optical (AMO) physics experimental platforms, and has led to several breakthroughs in quantum simulation, computing and metrology with neutral atoms\mycite{Ye_2008, Ludlow_2015, Saffman_2016, Gross_2017,Altman_2021,Kaufman_2021}.
The fundamental quantity relating the intensity of the applied laser field to the optical potential experienced by an atom is the dynamical, or AC, polarizability, which depends on the internal atomic state, and on the wavelength and polarization of the laser field.

While the AC polarizability of the electronic ground state provides information on atomic confinement\mycite{Grimm_2000}, knowledge of the excited states' polarizability is crucial for high-fidelity optical manipulation and detection of trapped atoms. 
Indeed, magic wavelengths, for which the differential polarizability between the ground and a specific excited state vanishes, are a fundamental tool for precision metrology\mycite{Katori_2003,Ye_2008, Lundblad_2010, Ludlow_2015}, coherent manipulation of optical qubits\mycite{Ammenwerth_2025,Lis_2023} and single-atom cooling and imaging schemes\mycite{McKeever_2003, Nemitz_2016,Yamamoto_2016,Norcia_2018,Saskin_2019,Aliyu_2021,Lis_2023,Bloch_2024,Grun_2024,Kroeze_2025}.
On the other hand, state-dependent potentials can be leveraged for narrow-line sub-Doppler cooling of single atoms in tight optical traps\mycite{Cooper_2018,Covey_2019,Urech_2022,Holzl_2023,Tao_2024}, for efficient preparation of quantum degenerate gases\mycite{Sonderhouse_2020, Chen_2022}, as well as for local addressing in extended many-body systems\mycite{Weitenberg_2011,Fukuhara_2013} and quantum computing architectures\mycite{Daley_2008,Pagano_2019,Lis_2023,Norcia_2023}.
Finally, state-selective manipulation of long-lived electronic states is an enabling feature for quantum simulation of multi-orbital\mycite{Gorshkov_2010,Riegger_2018,Ono_2021,Darkwah_2022} and impurity\mycite{KanaszNagy_2018,Amaricci_2025} models, lattice gauge theories\mycite{Surace_2023,Surace_2024}, as well as for the realization of fermionic quantum processors based on two-electron atomic species\mycite{GonzalezCuadra_2023}.

Accurate polarizability predictions are particularly valuable for alkaline-earth-like atoms (AELAs), whose applications in optical clocks and tweezer arrays have motivated substantial progress in their trapping and coherent control\mycite{Ludlow_2015,Cooper_2018,Norcia_2018,Saskin_2019,Heinz_2020,Jenkins_2022,Ma_2022,Huie_2023,Unnikrishnan_2024,Nakamura_2024,Ammenwerth_2025}.
However, predicting polarizabilities with experimentally useful accuracy remains challenging, as the results depend on the balance between contributions from multiple transitions, whose precise theoretical modeling requires elaborate \textit{ab initio} atomic structure calculations\mycite{Mitroy_2010, Dzuba_2010}.
In particular, uncertainties in transition strengths can become consequential around magic wavelengths, where different contributions nearly cancel.
Combining atomic-structure information with experimental constraints offers a practical route to refining polarizability models and improving their predictive accuracy\mycite{Hohn_2023}.

In this work, we present an experimentally informed approach to modeling polarizabilities of the \greenstate and \bluestate states of neutral ytterbium atoms, two states that are essential in cooling, imaging and state-control protocols.
Through a simple minimization procedure, based on tuning the coupling between the state under investigation and specific higher-lying levels, we identify a subset of relevant transitions whose line-strengths contribute the most to the model accuracy.
We use measured differential polarizability values from the literature and new spectroscopic measurements as constraints to optimize the strengths of the selected transitions.
We then employ our model to predict the polarizabilities and their uncertainties across visible and near-infrared wavelengths, achieving good agreement with experimental results.
More specifically, we apply the optimization procedure to \bosonYb and predict the polarizability of both \bosonYb and \fermionYb atoms for linearly polarized trapping light between 450\,nm and 850\,nm. 
Importantly, we identify the 790--850\,nm range as particularly favorable, since polarization angle tuning enables magic-trapping conditions for multiple sublevels of the \greenstate and \bluestate states, combining the advantages of magic conditions for both the narrow\mycite{Yamamoto_2016,Saskin_2019, Ma_2022,Lis_2023,Norcia_2023} and broad optical transitions\mycite{MuziFalconi_2025}.

\section{AC polarizability model}
\label{Sec. polarizability model}
An atom immersed in an oscillating electric field develops an induced dipole, whose oscillations are driven by the external field.
The complex AC polarizability relates the external field to the induced dipole and its real part, which we shall hereafter simply refer to as polarizability, characterizes the optical potential.
From second-order perturbation theory, the polarizability of an atom in an electronic state $|i\rangle$ can be expressed as a sum over the contributions of all available transitions $|i\rangle\rightarrow|f\rangle$, each weighted by the squared matrix element of the dipole operator\mycite{Mitroy_2010, Steck_2011,LeKien_2013}:
\begin{equation}
 \alpha(i,\omega,\hat{\varepsilon})
    = \frac{1}{\hbar}\sum_f
    \left[
        \frac{|\langle f|\hat{\varepsilon}\cdot\mathbf{d}|i\rangle|^2}
        {\omega_{i\rightarrow f}-\omega}
        +
        \frac{|\langle i|\hat{\varepsilon}\cdot\mathbf{d}|f\rangle|^2}
        {\omega_{i\rightarrow f}+\omega}
    \right]
    \label{Eq: alpha}
\end{equation}
where $\hbar\omega_{{i\rightarrow f}}=E_f-E_i$ denotes the energy difference between the initial and final state, $\omega$ is the light's angular frequency, $\hat\varepsilon$ is the light's polarization vector and $\textbf{d}$ is the dipole operator. 
Here, $f$ is an index that runs over all the considered $|f\rangle$ states and includes all the relevant quantum numbers.
For non spherically symmetric electronic states, i.e. states with $J\neq0$, the external electric field and the induced dipole are coupled in an anisotropic way and the polarizability needs to be generalized to a tensor.
This can then be decomposed into its irreducible scalar ($\alpha_\text{s}$), vector ($\alpha_\text{v}$) and tensor ($\alpha_\text{t}$) components, so that we can write the total polarizability of an atom in the hyperfine state $|F, m_F\rangle\equiv|L,S,J,I,F,m_F\rangle$ as\mycite{Steck_2011,LeKien_2013,Becher_2018}:
\begin{equation}
	\begin{split}  
    & \alpha (F,m_F,\omega, \hat{\varepsilon})  =  \alpha_\text{s}(F,\omega) +\\
    &\quad+ \sin(2\chi)\,\hat{k}\cdot\hat{z}\,\frac{m_F}{F}\alpha_\text{v}(F,\omega) +\\
    &\quad+ \frac{3m_F^2-F(F+1)}{F(2F-1)} \frac{3|\varepsilon_z|^2-1}{2}\alpha_\text{t}(F,\omega)
    \end{split}
    \label{Eq: polarizability}
\end{equation}
where $\hat{k}$ is the light propagation direction, $\varepsilon_z$ is the projection of the polarization along the quantization axis $\hat{z}$ and $\chi$ is the ellipticity parameter, defined by $\sin(2\chi) \equiv -i\left(\hat{\varepsilon}^*\times\hat{\varepsilon}\right)\cdot\hat{k}$\mycite{Grun_2024}.
For linearly polarized light it is useful to define $\theta$ as the angle between the quantization axis and the light polarization, such that $\varepsilon_z = \cos\theta$.
We note that Eq.~\eqref{Eq: polarizability} is exact only for linearly polarized light with $\theta =0$ ($\pi$-polarized) and circularly polarized light with $\hat{k}\,||\,\hat{z}$, i.e. when the polarizability operator is diagonal in the $|F,m_F\rangle$ basis.
For all other configurations, including linear polarization with $\theta\neq0$, the vector and tensor components couple different $|m_F\rangle$ states, and Eq.~\eqref{Eq: polarizability} remains valid as long as the quantization axis is defined by an external magnetic field inducing a Zeeman splitting much larger than these couplings, such that $m_F$ remains a good quantum number\mycite{LeKien_2013}.

Each irreducible polarizability component is obtained through a sum over states, similar to \refequ{alpha}, and depends on the $\langle F||\textbf{d}||F^\prime \rangle$ hyperfine-structure reduced matrix elements (RMEs) between state $|i\rangle$ and all other electronic states $|f\rangle$ included in the sum, as detailed in \refapp{calculations}.
In principle, this sum extends over all the states in the atomic spectrum, making its evaluation a very demanding atomic structure calculation.
However, for systems with one or two valence electrons the polarizability in the visible and near-infrared range is mostly determined by a few low-lying excited states %
and the sum over states can be truncated without compromising the accuracy of the predicted polarizabilities.
For the ${}^1\text{S}_0$, \clockstate and \greenstate states of Yb, the most relevant transitions have already been largely identified in previous works\mycite{Tang_2018,Ma_2022,Hohn_2023}.
On the other hand, we are not aware of works focusing on the polarizability of the \bluestate state.
We therefore include in the \bluestate polarizability calculation all singlet states for which transition data are available, up to $(6s17s)\,^1\text{S}_0$\mycite{Blagoev_1994}.
Higher-lying states have larger transition energies and weaker couplings to the \bluestate state, resulting in negligible contributions to the \bluestate polarizability at the wavelengths of interest. 
We sketch the electronic structure of ytterbium atoms in \reffig{1}(a), indicating the several excited states contributing to the polarizability of the ${}^{2S+1}\text{P}_1$ states.

Knowledge of the RMEs is paramount for estimating the polarizability with the sum-over-states approach.
These can be obtained with \textit{ab initio} theoretical methods, such as combined configuration-interaction and many-body perturbation theory (CI+MBPT) models\mycite{Dzuba_2010}.
However, obtaining accurate predictions of the AC polarizabilities of heavy atomic species like Yb with \textit{ab initio} calculations is particularly challenging due to the large number of configurations that need to be taken into account to reliably describe atomic wavefunctions\mycite{Mitroy_2010}.
Alternatively, RMEs can be extracted from experimentally measured lifetimes following the approach introduced in Ref.\mycite{Martin_2013} and detailed in \refapp{calculations}.
In summary, by knowing the lifetime of each higher-lying excited state and by approximating atomic energy levels as $LS$-coupling eigenstates, it is possible to determine the branching ratio of the decay channels of each higher-lying state, and thus the strength of the coupling between those levels and the state under investigation.
This approach enables extraction of RMEs from measured lifetime values, reducing the uncertainty related to the theoretical predictions of RME values for complex atoms like ytterbium. 

\subsection{Experimentally informed tuning of lifetimes}
\label{subsec. Experimentally informed tuning}
\begin{figure}[t]  
    \centering
    \includegraphics[width=\columnwidth]{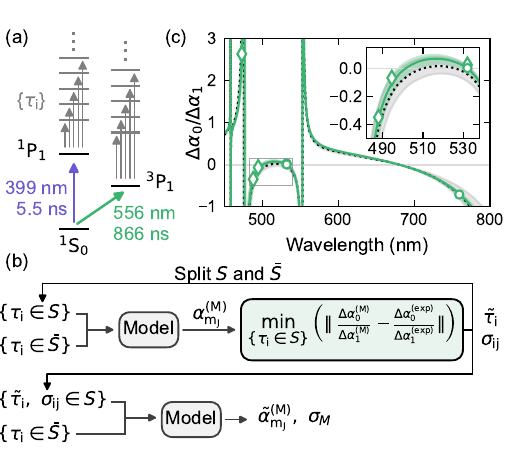}
    \caption{Experimentally informed polarizability model. (a) Simplified scheme of the considered ytterbium energy levels. 
    The polarizability of an electronic state is obtained by summing the contributions of many higher-lying levels and extracting the RMEs from the lifetime values \{$\tau_\text{i}$\}.
    (b) Scheme of the lifetimes tuning procedure. 
    We vary the lifetime values to minimize the difference between the predicted and measured differential polarizability ratios. 
    By applying the minimization procedure on various subsets of lifetimes, we identify the subset $S$ providing the best agreement with the experimental data. This procedure provides the optimal values of the lifetimes $\tilde{\tau}_i$ and their covariances $\sigma_{\text{ij}}$, which are then fed to the model to obtain the final polarizability predictions $\tilde{\alpha}_{m_J}^{\text{(M)}}$ and their uncertainty $\sigma_{M}$.
    (c) Predicted ratio between the ${}^1\text{S}_0-{}^3\text{P}_1\,|m_J = 0\rangle$ ($\Delta\alpha_0$) and the ${}^1\text{S}_0-{}^3\text{P}_1\,|m_J = \pm1\rangle$ ($\Delta\alpha_1$) differential polarizabilities for \bosonYb before (black dotted line) and after (green solid line) the minimization process.
    The shaded bands indicate the $68\%$-confidence interval of each model. Markers indicate experimental measurements obtained in our experiment ($\circ$) and from Refs.\mycite{Saskin_2019, Ma_2022} ($\lozenge$). All curves and data points refer to $\pi$-polarized trapping light. Inset: Zoom  of the 480--540\,nm region.
    }
    \label{Fig.1}
\end{figure}

When a sufficient number of higher-lying states are included, and their lifetimes are known with good precision, the presented model can provide good predictions of atomic polarizabilities. 
However, this approach still suffers from inaccuracies caused by uncertainties in the lifetime values as well as from the truncation of the sum over states and the $LS$-coupling approximation.
When the interplay between the contributions of several transitions complicates the shape of the polarizability curves, even relatively small inaccuracies 
can result in errors of several nanometers in the determination of magic and tune-out wavelengths.
Therefore, more accurate polarizability predictions, supplemented with their associated uncertainties, are a very valuable resource when choosing the most suitable trapping wavelengths for different quantum science applications.

In order to improve the accuracy of our polarizability model, we follow an experimentally informed approach based on tuning the lifetime of selected higher-lying states in order to minimize the discrepancy between the predicted polarizability values and a set of experimental measurements.
For the latter, we use measured values from the literature\mycite{Saskin_2019, Ma_2022, AbdelKarim_2025, MuziFalconi_2025} and complement them with new differential polarizability measurements obtained through blow-out spectroscopy in 532\,nm optical tweezers and in a 759\,nm optical dipole trap (see \refapp{experiment}). 
In the following, we present our approach by describing its application to the \greenstate state of \textsuperscript{174}Yb, which we use as reference isotope for the minimization procedure for both ${}^{2S+1}\text{P}_1$ states.

We outline the lifetimes tuning procedure in \reffig{1}(b).
Starting from the reported lifetimes {$\tau_\text{i}$} of all levels included in the sum over states, we compute the predicted polarizabilities  $\alpha_{m_J}^{\text{(M)}}$, where $m_J =0,\pm1$ indicates the magnetic quantum number of the sublevels in \greenstate and ${}^1\text{P}_1$. 
We then employ the distance between the predicted and measured values, weighted by the experimental uncertainty, as cost function for a least-squares minimization acting on the lifetimes of a subset of higher-lying excited states.
Since the experimental constraints are fewer than the transitions included in the sum over states, the minimization cannot be applied to the whole set of lifetimes.

To identify the subset of lifetimes whose tuning improves the accuracy of our model the most, we first apply the minimization procedure using individual lifetimes as free parameters and estimate the sensitivity of our model to each of them by repeating this procedure for all states included in the sum over states.
We then iteratively extend this approach to pairs and triplets of states, employing the final cost of the minimization function and the uncertainty in the final parameters to identify the subset $S$ which allows us to best match the experimental constraints (see \refapp{lifetimes tuning} for more details).
By applying the minimization procedure to only the lifetimes in $S$, while leaving the other values unchanged, we obtain both a set of optimized lifetimes $\{\tilde{\tau}_i\in S\}$ and their covariance matrix $\sigma_\text{ij}$.
Feeding these values into our model we find the experimentally informed polarizability predictions and their uncertainties, which we estimate by Monte Carlo sampling of the lifetimes.
Specifically, we assume that the lifetimes follow a multivariate normal distribution centered on their optimum values, with the covariance matrix $\sigma_\text{ij}$ for the tuned lifetimes and a diagonal covariance matrix given by the reported measurement uncertainties for the lifetimes outside of $S$.
We define the uncertainty of our model as the $68\%$-confidence interval obtained from sampling this multivariate distribution.

In \reffig{1}(c) we compare the model's predictions for the \greenstate state of \bosonYb and $\pi$-polarized trapping light, i.e. linear polarization with $\theta = 0^\circ$, before (black dotted line) and after (green solid line) the lifetimes tuning procedure. 
We find that tuning three lifetime values is sufficient to achieve very good agreement between model predictions and experimental measurements and to strongly reduce the model uncertainty, indicated by the shaded bands in \reffig{1}(c).
In particular, the discrepancy between the model and the experimental points is reduced from 1.3--39\,$\sigma_{E}$ to 0.01--1.5\,$\sigma_E$, depending on the specific measurement, where $\sigma_{E}$ indicates the uncertainty on the experimental values.
Moreover, all experimental values fall within the $68\%$-confidence interval of the model.
Before turning to the results for \fermionYb and for the \bluestate state, we discuss a few important aspects of our approach.

First, although the procedure returns new lifetime values and uncertainties, these should be regarded as effective parameters that absorb the approximations of the model, rather than as improved estimates of the true lifetimes.
Further, we emphasize that the accuracy of this experimentally informed approach depends on the precision of the available experimental measurements.
Polarizability measurements are often affected by large uncertainties due to errors in the calibration of experimental parameters, such as trap shape and light intensity.
When possible, we avoid such uncertainties by employing measurements of differential polarizability ratios as experimental constraints.
In particular, we use the ratio $\Delta\alpha_0/\Delta\alpha_1$, where $\Delta\alpha_{m_J} = \frac{\alpha_{m_J}-\alpha_{00}}{\alpha_{00}}$ is the differential polarizability between the ${}^1\text{S}_0$ ground state, with polarizability $\alpha_{00}$, and the ${}^{2S+1}\text{P}_1\,|m_J\rangle$ states, with polarizability $\alpha_{m_J}$. 
Crucially, this ratio can be directly obtained from spectroscopic measurements and it is not subject to experimental uncertainties on the trap light intensity\mycite{Ma_2022}.
We also note that a vanishing $\Delta\alpha_0/\Delta\alpha_1$ ratio indicates a magic trapping condition for the ${}^{2S+1}\text{P}_1\,|m_J = 0\rangle$ states.

Even though we employ the calibration-free $\Delta\alpha_0/\Delta\alpha_1$ ratio for our experimental constraints, computing the differential polarizability of the excited ${}^{2S+1}\text{P}_1\,$ states still requires knowledge of the absolute ground state polarizability $\alpha_{00}$. 
Owing to the simple electronic structure of the \groundstate state and to the smaller number of transitions included in the sum over states, we compute its polarizability with our bare model, without any parameter tuning.
To confirm the validity of this approach, we compare the predicted $\alpha_{00}$ with both theoretical and experimental values, finding good agreement with estimates of the static polarizability\mycite{Dzuba_2010}, with similar polarizability models\mycite{Hohn_2023} and with experimental measurements\mycite{Hohn_2023, Hohn_2026}.
Further, we experimentally determine the absolute \groundstate polarizability at 532\,nm through a combined measurement of trap depth and trap frequencies\mycite{Bloch_2024} in an optical tweezer trap (see \refapp{ground state}). 
We find $\alpha_{00}(532\,\text{nm}) = 11.3(1.4)\,\text{Hz/W\,cm}^2$, which is compatible with our predicted value of $11.9\,\text{Hz/W\,cm}^2$.
\section{Results for ytterbium polarizabilities}
\begin{figure*}[t!]  
    \centering
    \vspace{0pt}
    \includegraphics[width=1\textwidth]{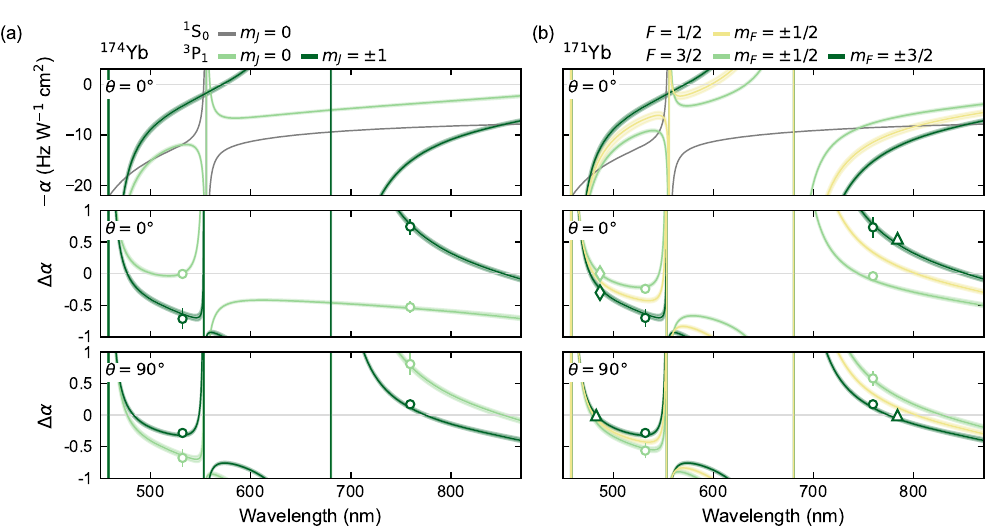}
    \caption{Polarizability of the \greenstate state of \bosonYb [(a)] and \fermionYb [(b)]. For both isotopes we report the predicted absolute polarizabilities (top) and differential polarizabilities for $\pi$-polarized trapping light (center) and for $\sigma$-polarized trapping light (bottom).
    Different colors denote different internal states, as indicated in the legend. 
    Circular markers ($\circ$) indicate differential polarizability measurements obtained through blow-out spectroscopy in our experiment, diamonds ($\lozenge$) and triangular ($\bigtriangleup$) markers denote measurements reported in Ref.\mycite{Ma_2022} and Refs.\mycite{Norcia_2023, Norcia_2024}, respectively. Solid lines indicate the median of the predicted polarizabilities obtained by sampling the lifetime values from the minimization results and shaded bands represent the $68\%$-confidence interval of the model.}
    \label{Fig.2}
\end{figure*}
We employ our experimentally informed model to predict the polarizabilities of the ${}^{2S+1}\text{P}_1$ states in the 450--850\,nm range.
Trapping wavelengths in this region of the electromagnetic spectrum are particularly attractive due to the presence of several magic trapping conditions and the availability of high-power laser sources.
As a consequence, most of the measured polarizability values
also lie within this region.
While our model can be applied to any ytterbium isotope, here we focus on \bosonYb and \textsuperscript{171}Yb.
In particular, the relevance of \fermionYb for quantum information processing schemes\mycite{Ma_2022, Jenkins_2022, Huie_2023, Lis_2023, Ma_2023, Norcia_2023, Muniz_2025, Senoo_2026, Zhang_2026, Peper_2025} motivates a strong interest towards precise polarizability measurements and predictions, aimed at finding favorable trapping conditions for high-fidelity cooling, imaging and state-manipulation protocols.
In order to demonstrate the predictive capabilities of our model for ${}^{171}\text{Yb}$, we apply the minimization procedure exclusively to \bosonYb and use its outputs, namely the optimized lifetime values and uncertainties, to predict \fermionYb polarizabilities also at wavelengths not included as constraints in the minimization.
We then compare our predictions to measured \fermionYb differential polarizabilities to confirm the validity of our approach and evaluate the accuracy of our model.
\subsection{\greenstate state}
As described in the previous section, we apply the lifetimes tuning procedure to improve the accuracy of our model for the \greenstate state of \textsuperscript{174}Yb, employing the experimental constraints reported in Table~\ref{Tab: constraints 3P1}.
We include two independent measurements at 532\,nm in order to provide a stronger constraint at this wavelength and match the well-established magic trapping condition for the ${}^3\text{P}_1\,|m_J = 0\rangle$ state\mycite{Yamamoto_2016,Saskin_2019,AbdelKarim_2025}.
\begin{table}[b]
    \bigskip
	\centering\small
    \setlength{\tabcolsep}{8pt}
	\begin{tabular} {c|c|c}
	\toprule
	\multicolumn{1}{c|}{Wavelength (nm)} & \multicolumn{1}{c|}{$\Delta\alpha_0/\Delta\alpha_1$} & \multicolumn{1}{c}{Source}  \\ 
	\midrule \midrule 
    472.9 & 2.63(35) & \cite{Ma_2022} \\
    487.9 & $-0.348(46)$ & \cite{Ma_2022} \\
    494.5 & $-0.067(34)$ & \cite{Ma_2022} \\
    532 &  0.027(15) & \cite{Saskin_2019} \\
    532 &  0.004(1) & \cite{AbdelKarim_2025} \\
    759.3 & $-0.71(3)$  & This work %\\
    \\
    \bottomrule
	\end{tabular}
	\caption{Experimental constraints on the differential polarizability ratio  $\Delta\alpha_0/\Delta\alpha_1$ employed in the lifetimes tuning procedure for the \bosonYb \greenstate state, with their respective uncertainties. All data refer to $\pi$-polarized trapping light.}
	\label{Tab: constraints 3P1}
\end{table}

With these constraints, we find that the minimization procedure converges reliably when we employ at most three free parameters, corresponding to the number of lifetimes in $S$.
Indeed, trying to include more parameters leads to a large uncertainty in the final values, indicating a poorly constrained model. 
Through the procedure outlined in Sec.~\ref{subsec. Experimentally informed tuning}, we find that these three parameters correspond to the lifetimes of the following states: %
$(6s7s)\,^3\text{S}_1$ ($\tau =15.9\pm1.9\,$ns\mycite{Baumann_1985}), $(6p^2)\,^3\text{P}_0$ ($\tau = 4.15\,$ns\mycite{Karacoban_2011}) and $(6p^2)\,^3\text{P}_2$ ($\tau = 3.39\,$ns\mycite{Karacoban_2011}).
The $(6s7s)\,^3\text{S}_1$ state is connected to the \greenstate state by a broad optical transition at 680.1\,nm, which influences the polarizability in the $\sim$500--850\,nm region, while the other two states involve even broader blue and near-UV transitions, which affect the shape of the polarizability curve in the short-wavelength region and provide an overall offset for longer wavelengths.
As the lifetime of the $(6s7s)\,^3\text{S}_1$ state is the result of an experimental measurement, we use its uncertainty to bound the optimization procedure.
In contrast, the lifetimes of the two $(6p^2)\,^3\text{P}_{0,2}$ states are obtained from \textit{ab initio} calculations and we therefore allow for a larger bound of $\pm1.5\,$ns when tuning these values.
After tuning, we find the optimal set of lifetimes of the three states to be 16.8(4)\,ns, 4.9(3)\,ns and 2.7(3)\,ns, respectively, where we report the standard deviation of the optimized values as uncertainty.
We note that the optimal value for the $(6s7s)\,^3\text{S}_1$ lifetime is well within its experimental uncertainty.
On the other hand, the $(6p^2)\,^3\text{P}_{0,2}$ lifetimes do not have an associated experimental uncertainty, and the optimal values deviate from different theory estimates by an amount that is less than the peak-to-peak deviation between the theoretical values\mycite{Karacoban_2011}.
Inserting the optimized lifetimes into our polarizability model, we find good agreement between our predictions and experimentally measured differential polarizabilities at 532\,nm\mycite{AbdelKarim_2025} and at 759.3\,nm for both $\pi$-polarized ($\theta=0^\circ$) and $\sigma$-polarized (linear, $\theta = 90^\circ$) trapping light, as shown in \reffig{2}(a).
The fact that the predictions of our model, which has been tuned on ratios, also reproduce the individual differential polarizabilities supports, within the model accuracy, the reliability of our predictions of the ground state polarizability.

To cross-check the validity of our approach and verify its predictions of polarizability values beyond those employed in the lifetimes tuning, we compute the polarizability of the \greenstate state for \fermionYb without further tuning of any parameter.
We show our results in \reffig{2}(b).
For $\pi$-polarized trapping light, we successfully predict the differential polarizabilities at 487\,nm, including the magic trapping condition for the  ${{}^3\text{P}_1\,|F = 3/2, m_F  = \pm1/2\rangle}$ states\mycite{Ma_2022}. 
We also find good agreement with differential polarizability measurements at 532\,nm and at 759.3\,nm, as well as with the ${{}^3\text{P}_1\,|F = 3/2, m_F  = \pm3/2\rangle}$ value at 783.8\,nm\mycite{Norcia_2024}.
For $\sigma$-polarized light we find good agreement with measurements at 532\,nm and 759.3\,nm as well as with the two magic wavelengths for the ${{}^3\text{P}_1\,|F = 3/2, m_F  = \pm3/2\rangle}$ states at 483\,nm and 783.8\,nm\mycite{Norcia_2023,Norcia_2024}.

Going beyond comparison with experimental measurements, we predict two new near-infrared magic wavelengths for $\pi$-polarized light, with ${{}^3\text{P}_1\,|F = 3/2, m_F  = \pm1/2\rangle}$ reaching magic conditions at 
$745(2.5)$\,nm,
and ${{}^3\text{P}_1\,|F = 3/2, m_F  = \pm3/2\rangle}$ at 
$852(7)$\,nm.
We also note that the ${}^3\text{P}_1\,|F = 1/2, m_F  = \pm1/2\rangle$ states have a vanishing tensor component and their polarizability sits between that of the sublevels of the ${}^3\text{P}_1\,|F = 3/2\rangle$ hyperfine manifold.
As discussed below, the polarizability of the $|F=3/2\rangle$ states can therefore be angle tuned without affecting those of the $|F=1/2\rangle$ levels, achieving a condition for which all \greenstate sublevels share the same polarizability, given by the scalar component alone.

\subsection{\bluestate state}
\begin{figure*}[t]  
    \centering
    \vspace{0pt}
    \includegraphics[width=1\textwidth]{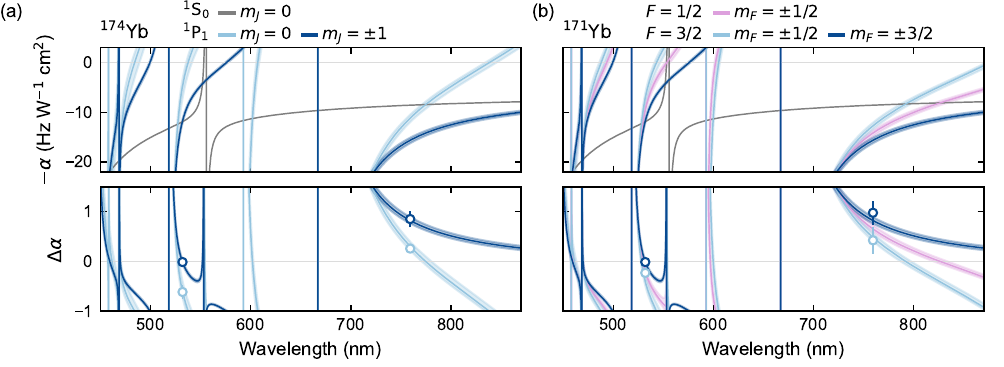}
    \caption{Polarizability of the \bluestate state of \bosonYb [(a)] and \fermionYb [(b)]. For both isotopes we show the predicted absolute (top) and differential (bottom) polarizabilities for $\pi$-polarized trapping light.
    Different colors denote different internal states, as indicated in the legend. 
    Markers indicate differential polarizability measurements obtained through blow-out spectroscopy in our experiment. 
    Solid lines indicate the median of the predicted polarizabilities obtained by sampling the lifetime values from the minimization results and shaded bands represent the $68\%$-confidence interval of the model.}
    \label{Fig.3}
\end{figure*}
We further employ our experimentally informed approach to model the polarizability of the \bluestate state, which is particularly relevant for low-loss sub-millisecond single-atom detection schemes\mycite{MuziFalconi_2025,Senoo_2026,Yokoyama_2026}.
In this case, however, the low number of available measurements prevents us from employing differential polarizability ratios as experimental constraints.
Indeed, to the best of our knowledge, differential polarizabilities between the \groundstate and the \bluestate states have only been measured in our experiment at 532\,nm and 759.3\,nm and in Ref.\mycite{Yokoyama_2026}, also at 532\,nm.
This results in only two independent values of the $\Delta\alpha_0/\Delta\alpha_1$ ratio, which are not sufficient to constrain the model.
Motivated by the good agreement with experimental data for both the $\Delta\alpha_0/\Delta\alpha_1$ ratio and the individual $\Delta\alpha_{0,1}$ values for the \greenstate state, we opt to employ the differential $\Delta\alpha_{0,1}$ polarizabilities instead of their ratios as constraints for our model.
This results in four experimental constraints, as shown in Table~\ref{Tab: constraints 1P1}.
\begin{table}[t]
    \bigskip
	\centering\small
    \setlength{\tabcolsep}{8pt}
	\begin{tabular} {c|c|c}
	\toprule
	\multicolumn{1}{c|}{Wavelength (nm)} & \multicolumn{1}{c|}{$\Delta\alpha$} & \multicolumn{1}{c}{Source}  \\ 
	\midrule \midrule 
    532 ($m_J = 0$) & $-0.61(14)$ & \cite{MuziFalconi_2025} \\
    532 ($m_J = \pm1$) & $-0.011(9)$ & \cite{MuziFalconi_2025} \\
    759.3 ($m_J = 0$) & 0.26(7)  & This work \\
    759.3 ($m_J = \pm1$) & 0.85(17) & This work 
    \\
    \bottomrule
	\end{tabular}
    \caption{Experimental constraints on the differential polarizabilities  $\Delta\alpha_0$ and $\Delta\alpha_1$ employed in the lifetimes tuning procedure for the \bosonYb \bluestate state, with their respective uncertainties. All data refer to $\pi$-polarized trapping light.}
	\label{Tab: constraints 1P1}
\end{table}

Similar to the \greenstate case, the minimization process converges reliably when employing three lifetimes as parameters.
We find that these correspond to the lifetimes of the following states: $(6s11s)\,{}^1\text{S}_0$ ($\tau = 15.6\pm2.3$\,ns), $(6s6d)\,{}^1\text{D}_2$ ($\tau = 35.2\pm1.0$\,ns), and $(6s9d)\,{}^1\text{D}_2$ ($\tau = 16.1\pm0.7$\,ns)\mycite{Blagoev_1994}.
Interestingly, while the ${}^1\text{P}_1\rightarrow(6s6d)\,{}^1\text{D}_2$ transition sits at 667\,nm, both the ${}^1\text{P}_1\rightarrow(6s11s)\,{}^1\text{S}_0$ and the ${}^1\text{P}_1\rightarrow(6s9d)\,{}^1\text{D}_2$ are close to 439.5\,nm, and one would therefore expect them to be extremely correlated.
However, $(6s11s)\,{}^1\text{S}_0$ is a $J=0$ state and, for $\pi$-polarized light, it is not coupled to the ${}^1\text{P}_1\,|J=1,m_J = \pm1\rangle$ states, which therefore require a further transition, i.e. ${}^1\text{P}_1\rightarrow(6s9d)\,{}^1\text{D}_2$, to tune their polarizability in that region of the spectrum.
With bounds set by the uncertainties reported in Ref.\mycite{Blagoev_1994}, all three lifetimes saturate their bounds and we therefore widen these bounds until the minimization converges within them, obtaining 7.5(3.6)\,ns, 27.0(1.3)\,ns, and 11.2(8)\,ns.
All three are significantly shorter than the literature values, suggesting that the fit compensates for some missing transition in the sum over states.
As for the \greenstate case, we find that the minimization process significantly improves the accuracy of the model, reducing the discrepancy with the experimental data from 0.6--8.4\,$\sigma_E$ to 0.01-0.15\,$\sigma_E$.

We show the experimentally informed model predictions for the \bluestate state and $\pi$-polarized trapping light in \reffig{3}.
Notably, the lower number and larger uncertainty of experimental constraints result in a larger uncertainty in the model predictions compared to the \greenstate case.
Nonetheless, we still find good agreement between our model and the available differential polarizability measurements for \bosonYb and ${}^{171}\text{Yb}$.
In particular, we reproduce the magic condition for the stretched transitions at 532\,nm\mycite{MuziFalconi_2025} and we predict that all stretched sublevels with $m_F = \pm F$
are more confined than the ground state in the 670--900\,nm range.
On the other hand, the non-stretched states are more confined at shorter wavelengths, as observed in Ref.\mycite{Senoo_2026}, and show a magic trapping condition at $774.1\asym{6.8}{3.7}$\,nm for \bosonYb and at $791.9\asym{7.7}{4.9}$\,nm for ${}^{171}\text{Yb}$.
Even in the absence of magic trapping, the large confinement of the \bluestate sublevels in the near-infrared region could be leveraged for fast non-destructive readout on the \bluetransition transition\mycite{MuziFalconi_2025,Senoo_2026, Yokoyama_2026}.

\subsection{Angle tuning}
\begin{figure*}[t] 
    \centering
    \vspace{0pt}
    \includegraphics[width=1\textwidth]{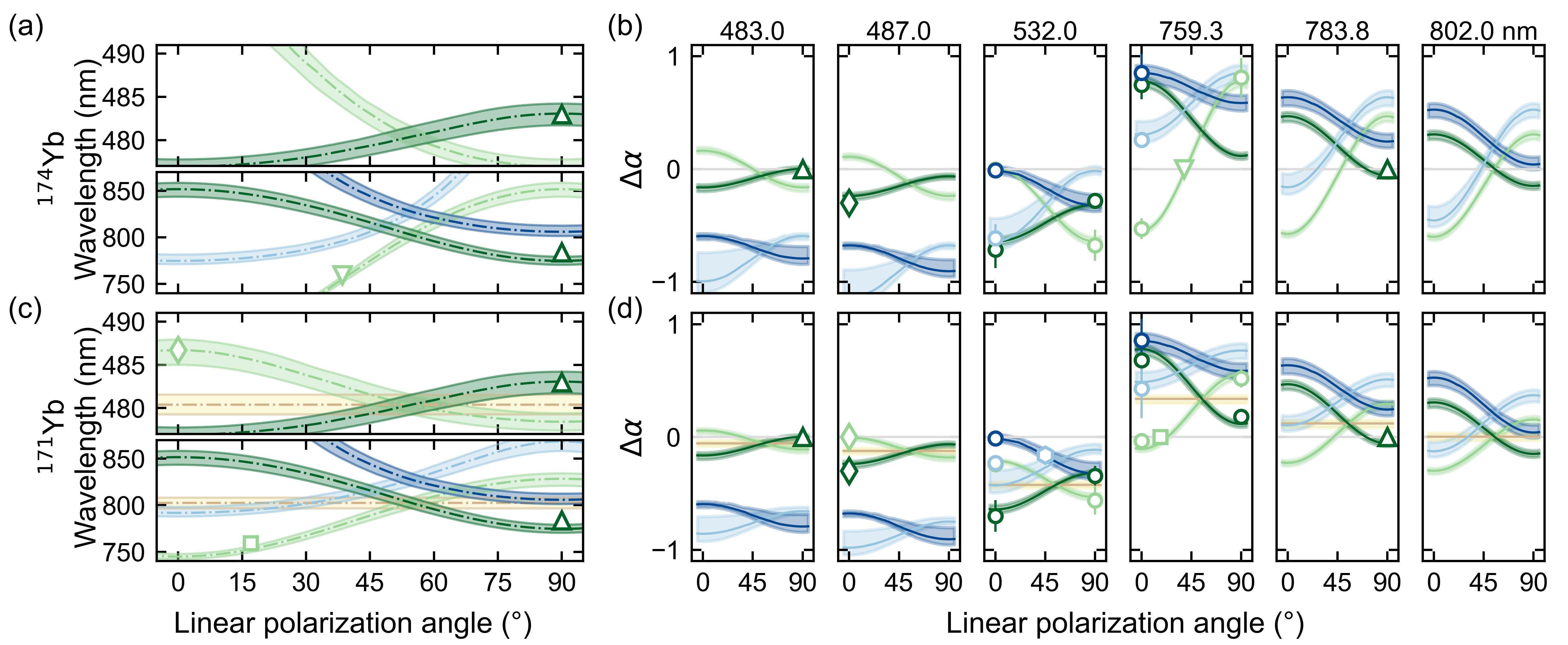}
    \caption{Angle tuning for magic-trapping conditions. Left: dependence on polarization angle and wavelength of the magic trapping conditions, indicated by the dash-dotted line, for different electronic states of \bosonYb [(a)] and \fermionYb [(c)].
    Right: angle dependence of the differential polarizability of the electronic states of  \bosonYb [(b)] and \fermionYb [(d)] for selected wavelengths.
    Different colors indicate different electronic levels. 
    In (a) and (b):
    light green: ${}^3\text{P}_1\,| m_J  = 0\rangle$; dark green: ${}^3\text{P}_1\,|m_J  = \pm1\rangle$;
    light blue: ${}^1\text{P}_1\,| m_J  = 0\rangle$; dark blue: ${}^1\text{P}_1\,|m_J  = \pm1\rangle$.
    In (c) and (d): 
    light green: ${}^3\text{P}_1\,|F=3/2,  m_F  = \pm1/2\rangle$; 
    dark green: ${}^3\text{P}_1\,|F=3/2,  m_F  = \pm3/2\rangle$;
    yellow: ${}^3\text{P}_1\,|F=1/2,  m_F  = \pm1/2\rangle$;
     light blue: ${}^1\text{P}_1\,|F=3/2,  m_F  = \pm1/2\rangle$; 
    dark blue: ${}^1\text{P}_1\,|F=3/2,  m_F  = \pm3/2\rangle$.
    Circles ($\circ$) denote experimental measurements obtained in this work, while downward triangles ($\bigtriangledown$) are from Ref.\mycite{Hohn_2026}, 
    upward triangles ($\bigtriangleup$) from Refs.\mycite{Norcia_2023,Norcia_2024}, diamonds ($\lozenge$) from Ref.\mycite{Ma_2022}, squares ($\square$) from Ref.\mycite{Lis_2023} and the hexagon  ($\hexagon$) at 532\,nm from Ref.\mycite{Yokoyama_2026}. 
    }
    \label{Fig.5}
\end{figure*}
For linearly polarized trapping light, the dependence of the polarizability on the angle $\theta$ between the polarization direction and the quantization axis enables tuning of differential polarizabilities between electronic states with non-zero differential tensor polarizability.
This angle tuning approach has been applied to achieve magic trapping conditions for narrow-line cooling transitions in AELAs\mycite{Norcia_2018, Lis_2023, Hohn_2026} and its generalization to traps of tunable ellipticity has enabled the finding of magic conditions for magnetic lanthanides\mycite{Bloch_2024, Grun_2024}, where tuning of the vector component is also necessary.

As our model directly computes the irreducible polarizability components, that combine linearly to give the total polarizability [see \refequ{polarizability}], we can employ our experimentally informed model to predict polarizability values for arbitrary trap polarization.
However, the lack of any experimental constraint for the vector component may reduce the accuracy of predictions for traps with circular or elliptical polarization.
In the following, we therefore focus on linearly polarized traps and investigate the dependence of differential polarizabilities on the angle $\theta$.

As angle tuning rescales the tensor contribution, a specific $|m_F\rangle$ sublevel can be rendered magic whenever the ground-state polarizability lies between its values at $\theta=0^\circ$ and $\theta=90^\circ$.
Therefore, whenever two such states have differential polarizabilities with opposite sign % 
it is possible to find a specific angle $\theta$ which mixes the tensor shift of the two and leads to a magic trapping condition for the dressed state.  
For ytterbium atoms, this condition is met for both the \greenstate and \bluestate states in the near-infrared region of the spectrum, where the \groundstate polarizability sits between that of the different sublevels of the investigated excited states (see \reffig{2} and \reffig{3}).
We can therefore find specific angles producing magic trapping conditions for either state, with the precise wavelength and angle being isotope- and state-dependent.
Notably, the $759.3\,$nm clock-magic wavelength can be rendered magic for the ${}^3\text{P}_1\,|J=1,m_J = 0\rangle$ state of \bosonYb and ${}^3\text{P}_1\,|F=3/2,m_F = \pm1/2\rangle$ states of \fermionYb for $\theta=38.5(9)^\circ$\mycite{Hohn_2026} and $\theta\simeq17^\circ$\mycite{Lis_2023}, respectively.
An isotope-independent magic condition for the stretched states of the \greenstate state has also been observed for $\theta = 90^\circ$ at $783.8\,$nm\mycite{Norcia_2023,Norcia_2024}.

\reffig{5} shows the predicted angle and wavelength dependence of magic trapping conditions for the states considered in this work. 
Our predicted angle-tuning curves reproduce faithfully the available experimental measurements, and further indicate that magic trapping conditions can be achieved in the 770--850\,nm region for all Zeeman sublevels of both the \greenstate and \bluestate states of \textsuperscript{174}Yb, with the range being reduced to 790--850\,nm for ${}^{171}\text{Yb}$.
This suggests that this wavelength region, which has only recently started to attract attention\mycite{Norcia_2023, Norcia_2024, Senoo_2026}, holds significant potential for the implementation of in-trap cooling and imaging schemes, which generally benefit from magic trapping conditions.
Even more, angle tuning in the near-infrared region allows a single trapping wavelength to be rendered magic for different states at different stages of an experiment, as discussed in \refapp{extra}.

In \reffig{5} we also show the angle dependence of the differential polarizabilities for a set of fixed wavelengths to highlight the role of angle tuning in reaching multiple magic conditions for a single trapping wavelength.
We note that the specific angle $\theta=54.7^\circ$ satisfies $3\cos^2\theta -1 = 0$, resulting in a cancellation of the tensor light shift and in an $m_F$-independent polarizability.
Focusing on the \greenstate state, this effect, combined with the wavelength dependence of the scalar polarizability, results in simultaneous magic wavelengths for all the magnetic sublevels at 480.3(1.2)\,nm and 802(5)\,nm.
The first wavelength could be particularly attractive for experiments relying on the \greentransition transition for cooling, internal state manipulation, and imaging,
especially for optical tweezer experiments, where the short wavelength results in tight optical traps, which, combined with the large absolute polarizability, ensure deep trapping with moderate power.
However, at this wavelength the \bluestate state is significantly less trapped than the ground state, hindering imaging schemes based on scattering on the broad 399\,nm transition.
Conversely, the near-infrared 802(5)\,nm wavelength provides angle-independent magic trapping for states in the ${}^3\text{P}_1|F=1/2\rangle$ manifold, and angle-tuned magic conditions for all states in the ${}^3\text{P}_1|F=3/2\rangle$ and ${}^1\text{P}_1|F=3/2\rangle$ manifolds.
This wavelength can achieve magic conditions for all cooling transitions in neutral ytterbium, and provides an appealing choice for many experiments not requiring magic trapping conditions on the ultranarrow clock transition.

\section{Conclusions and Outlook}
In conclusion, we have provided predictions for the ${}^{2S+1}\text{P}_1$-state polarizabilities of the most commonly used ytterbium isotopes, complementing previous empirical approaches for the \greenstate and \clockstate states\mycite{Hohn_2023, Hohn_2026}.
We performed new differential polarizability measurements at 532\,nm and 759\,nm, allowing us to constrain and validate our model for both the \greenstate and \bluestate states. 
Focusing on ${}^{171}\text{Yb}$, we identified 790--850\,nm as a particularly attractive range, where a single wavelength can achieve simultaneous magic trapping for \greenstate and \bluestate sublevels through angle tuning. 
At 802(5)\,nm, all $^3$P$_1$ sublevels are simultaneously magic at $\theta=54.7^\circ$ and the $^1$P$_1$ sublevels can also be rendered magic with different angles, indicating this wavelength as particularly versatile for experiments not requiring clock-magic trapping.
By relaxing the requirements on magic trapping of all states, favorable conditions can also be found at 780\,nm or 840\,nm, for which laser sources with $>10\,$W output power are readily available. 
These results call for additional differential polarizability measurements at near-infrared wavelengths.

Our model also predicts the polarizability of the ${}^{2S+1}\text{P}_1$ states of ${}^{173}\text{Yb}$ (see \refapp{extra}), which is well suited to quantum simulations of SU($N$)-symmetric models\mycite{Gorshkov_2010, Taie_2010,Pagano_2014,Taie_2016, Hofrichter_2016,Taie_2022,Pasqualetti_2024} and the development of qudit-based computing architectures\mycite{Krondorfer_2026}. 
As the lifetimes tuning affects the RMEs at the fine-structure level, we expect that the optimal lifetime values for one isotope will directly transfer to all others. 
Moreover, our approach could be extended to any other atomic species, provided that enough experimental measurements are available. 
We expect that a few experimental measurements will be sufficient to constrain the model for other atomic species (see \refapp{lifetimes tuning}).
Indeed, experimentally informed predictions for linearly polarized light are obtained by tuning the scalar and tensor polarizability components and therefore require tuning of at least two higher-lying states with different $J^\prime$, while a third one is necessary for tuning the vector component.
The latter is particularly relevant for the trapping of magnetic lanthanide atoms, such as erbium and dysprosium, whose complex atomic structure makes the computation of even the ground state polarizabilities notoriously challenging\mycite{Ravensbergen_2018,Becher_2018,Bloch_2024, Grun_2024,Journeaux_2026}.
In this case, our approach could also be applied, employing as constraints a set of measured absolute ground state polarizabilities, for which measurement approaches free from the large uncertainties associated with trapping beam calibrations have been recently demonstrated\mycite{Journeaux_2026}. 
By extending it to other atomic species, our approach can provide guidance in the choice of trapping wavelengths in several lattice and tweezer experiments employing optical manipulation schemes for quantum science applications.

\begin{acknowledgments}
We thank J.~Thompson, M.~Peper and R.~Kroeze for insightful discussions about the lifetimes tuning approach and the approximations in the polarizability model, and O.~Abdel Karim for early contributions to the measurement of light shifts. This work has received financial support from the European Research Council (ERC) under the European Union’s Horizon 2020 research and innovation programme (project OrbiDynaMIQs, GA No.~949438), and from the Italian MUR under the FARE 2020 programme (project FastOrbit, Prot.~R20WNHFNKF). This work has also received funding from the European Union under the Horizon Europe program HORIZON-CL4-2022-QUANTUM-02-SGA (project PASQuanS2.1, GA no.~101113690), and by the Next Generation EU (Missione 4, Componente 1) under the PNRR MUR project PE0000023-NQSTI. A.M.F.~acknowledges support from QuantERA project DigiAnaQsim (DFG Project number 583931419, co-funded by the European Commission). P.L.~acknowledges support from Germany’s Excellence Strategy EXC2181/1-390900948 (Heidelberg Excellence Cluster STRUCTURES). 
AI tools have been used in the final stages of this work to debug the polarizability code, optimize the procedure for lifetimes tuning and to support the interpretation of the results. The code and data employed for the polarizability calculations are available at \url{https://github.com/Alessandromuzifalconi/yb-polarizability}.
\end{acknowledgments}

\medskip
\noindent\textit{Note added} -- While completing this manuscript, we became aware of a related work\mycite{AtomTwinGitHub}, which includes experimentally benchmarked polarizability models for the ${}^3\text{P}_1$ state of \bosonYb and ${}^{171}\text{Yb}$.

\appendix
\section{POLARIZABILITY CALCULATIONS}\label{App: calculations}
Here, we provide more details about the calculations employed in the polarizability model.
As described in the main text, the full polarizability tensor can be decomposed into its irreducible scalar, vector and tensor components [see \refequ{polarizability}].
The three irreducible components of the polarizability tensor are explicitly written as\mycite{Steck_2011,LeKien_2013}:
\begin{equation}
	\begin{split}
		& \alpha_\text{s}(F,\omega) = \sum_{F^\prime} \frac{2}{3}\frac{\omega_{J\rightarrow J^\prime}}{\hbar(\omega_{J\rightarrow J^\prime}^2-\omega^2)}|\langle F||\textbf{d}||F^\prime\rangle|^2 \\
		& \alpha_\text{v}(F,\omega) = \sum_{F^\prime}(-1)^{F^\prime+F+1}\sqrt{\frac{6F(2F+1)}{F+1}} \times \\ & \qquad\quad\times\frac{\omega}{\hbar(\omega_{J\rightarrow J^\prime}^2-\omega^2)} 
		\begin{Bmatrix}
			1 & 1 & 1 \\[+1ex] F & F & F^\prime
		\end{Bmatrix}
		|\langle F||\textbf{d}||F^\prime\rangle|^2\\
		& \alpha_\text{t}(F,\omega) = \sum_{F^\prime}(-1)^{F^\prime+F}\sqrt{\frac{40F(2F+1)(2F-1)}{3(F+1)(2F+3)}} \times \\ 
        & \qquad\quad\times \frac{\omega_{J\rightarrow J^\prime}}{\hbar(\omega_{J\rightarrow J^\prime}^2-\omega^2)}
		\begin{Bmatrix}
			1 & 1 & 2 \\[+1ex] F & F & F^\prime
		\end{Bmatrix}
		|\langle F||\textbf{d}||F^\prime\rangle|^2
	\end{split}
	\label{Eq: scalar vector tensor}
\end{equation}
where $\hbar\omega_{J\rightarrow J^\prime}$ is the energy difference between the ground and excited states, neglecting the hyperfine splitting so that the transition energy does not depend on the $F$ quantum number; the terms in curly brackets are the Wigner 6\textit{j} symbols and $|\langle F||\textbf{d}||F^\prime\rangle|^2$ are the squared reduced dipole matrix elements (RMEs).
Here, the sum runs over all relevant excited states $|F^\prime\rangle \equiv |L^\prime S^\prime J^\prime I F^\prime\rangle$.
Computing the irreducible polarizability components then requires knowledge of the quantum numbers, transition energies, and RMEs of all the involved states.
In the following, we will describe how we extract the RMEs from measured excited states' lifetimes.
\subsection*{Reduced dipole matrix elements from excited-state lifetimes}
The squared RMEs quantify the coupling strength between two states and can be extracted from the lifetime of the excited state\mycite{Martin_2013}.
In particular, we can relate the inverse lifetime of a fine-structure state $|J^\prime\rangle \equiv |L^\prime S^\prime J^\prime\rangle$ with the fine-structure RME $|\langle J||\textbf{d}||J^\prime\rangle|^2$ as\mycite{Martin_2013, Hohn_2023}:
\begin{equation}
	\begin{split}
		 |\langle J||\textbf{d}||J^\prime\rangle|^2 
     = \frac{3\pi\varepsilon_0\hbar c^3}{\tau_{J^\prime}} \frac{1}{\tilde{\omega}_{J^\prime}^3}\left(2L^\prime+1\right)\left(2J^\prime+1\right)
    \begin{Bmatrix}
        L & L^\prime & 1 \\[+1ex] J^\prime & J & S
    \end{Bmatrix}
    ^2
	\end{split}
    \label{Eq: RME and tau}
\end{equation}
where we have used the Wigner--Eckart theorem to decompose the total and orbital angular momentum RME components.
We also define $\tilde{\omega}_{J^\prime}^3$ as the weighted sum of the transition energies between state $|J^\prime\rangle$ and all available lower-lying states $|J^{\prime\prime}\rangle$: 
\begin{equation}
	\tilde{\omega}_{J^\prime}^3 = \sum_{J^{\prime\prime}} \omega^3_{J^{\prime\prime}\rightarrow J^\prime} 
	(2J^{\prime\prime}+1)(2L^\prime+1)	
	\begin{Bmatrix}
		L^{\prime\prime} & L^\prime & 1 \\[+1ex] J^\prime & J^{\prime\prime} & S^{\prime\prime}
	\end{Bmatrix}
	^2
	\label{Eq: omega tilde}
\end{equation}
Therefore, the squared RME between two states is proportional to the inverse lifetime of the excited state, weighted by the relative strength of the coupling to the ground state, compared to the coupling between all other low-lying states, i.e. by its branching ratio.
Knowing $|\langle J||\textbf{d}||J^\prime\rangle|^2$ we can use the Wigner-Eckart theorem again to decompose the hyperfine-structure RME as\mycite{Steck_2011}:
\begin{equation}
	|\langle F||\textbf{d}||F^\prime \rangle|^2 = |\langle J||\textbf{d}||J^\prime \rangle|^2 \left(2J+1\right)\left(2F^\prime+1\right)		\begin{Bmatrix}
		J & J^\prime & 1 \\[+1ex] F^\prime & F & I
	\end{Bmatrix}
    ^2
	\label{Eq: matrix element F}
\end{equation}
By inserting \refequ{matrix element F} in \refequ{scalar vector tensor} and performing the sum over states, we can finally determine the irreducible components of the polarizability tensor.

\begin{table}[!t]
    \medskip
    \centering\small
    \setlength{\tabcolsep}{3.5pt}
    % Header row, repeated for each block
    \newcommand{\hdr}{\textbf{Final state} & \textbf{{\boldmath$\lambda$}\,(nm)} & \textbf{{\boldmath$\tau$}\,(ns)} & {\boldmath$\beta$} & \textbf{{\boldmath$\Gamma$}\,(10\textsuperscript{6} s\textsuperscript{-1})} & \textbf{Source} \\}
    \begin{tabular}{c|c|c|c|c|c}
    \multicolumn{6}{c}{\textbf{Transitions from (6s\textsuperscript{2})\,\textsuperscript{1}S\textsubscript{0}}} \\
    \toprule
    \hdr
    \midrule\midrule
    (6s6p)\,$^1$P$_1$       & 398.91 & 5.464 & 1      & 183.03 & \cite{Takasu_2004} \\
    (6s6p)\,$^3$P$_1$       & 555.80 & 866.1 & 1      & 1.15   & \cite{Blagoev_1994} \\
    $(7/2,\,5/2)_{J=1}$     & 346.54 & 14.4  & 1      & 69.44  & \cite{Blagoev_1994} \\
    (6s7p)\,$^1$P$_1$       & 246.52 & 8.9(3)   & 0.996 & 111.96 & \cite{Blagoev_1994} \\
    (6s8p)\,$^1$P$_1$       & 227.18 & 39.1(3.5)  & 0.989 & 25.29  & \cite{Blagoev_1994} \\
    \bottomrule
    \addlinespace[1.5em]
    \multicolumn{6}{c}{\textbf{Transitions from (6s6p)\,\textsuperscript{3}P\textsubscript{1}}} \\
    \toprule
    \hdr
    \midrule\midrule
    (6s\textsuperscript{2})\,$^1$S$_0$ & $-555.80$ & 866.1 & 1      & 1.15   & \cite{Blagoev_1994} \\
    (6s5d)\,$^3$D$_1$   & 1539.15 & 329.3(7.1) & 0.352 & 1.07   & \cite{Beloy_2012} \\
    (6s5d)\,$^3$D$_2$   & 1479.30 & 460(30)   & 0.879 & 1.91   & \cite{Bowers_1996}  \\
    (6s7s)\,$^3$S$_1$  & 680.15  & 15.9(1.9)  & 0.395 & 24.85  & \cite{Baumann_1985} \\
    (6s6d)\,$^3$D$_1$  & 458.36  & 22.7(7)  & 0.397 & 17.49  & \cite{Baumann_1985} \\
    (6s6d)\,$^3$D$_2$  & 457.75  & 24.2(1.2)  & 0.793 & 32.78  & \cite{Baumann_1985} \\
    (6s8s)\,$^3$S$_1$  & 423.32  & 34.3(4.2)  & 0.371 & 10.83  & \cite{Baumann_1985} \\
    (6s7d)\,$^3$D$_1$  & 379.95  & 38.4(1.7)  & 0.400 & 10.43  & \cite{Baumann_1985} \\
    (6s7d)\,$^3$D$_2$  & 379.92  & 66.5(3.6)  & 0.786 & 11.82  & \cite{Baumann_1985} \\
    (6p\textsuperscript{2})\,$^3$P$_0$ & 409.08 & 4.15 & 1 & 240.96 & \cite{Karacoban_2011} \\
    (6p\textsuperscript{2})\,$^3$P$_1$ & 387.40 & 3.34 & 0.263 & 78.78  & \cite{Karacoban_2011} \\
    (6p\textsuperscript{2})\,$^3$P$_2$ & 373.58 & 3.39 & 0.289 & 85.31  & \cite{Karacoban_2011} \\
    \bottomrule
    \addlinespace[1.5em]
    \multicolumn{6}{c}{\textbf{Transitions from (6s6p)\,\textsuperscript{1}P\textsubscript{1}}} \\
    \toprule
    \hdr
    \midrule\midrule
     (6s\textsuperscript{2})\,$^1$S$_0$  & -398.91  & 5.464 & 1 &  183.03 & \cite{Takasu_2004} \\
    (6s7s)\,$^1$S$_0$  & 1077.30 & 45.8(1.0) & 0.828 & 18.09 & \cite{Blagoev_1994}  \\
    (6s8s)\,$^1$S$_0$  & 592.71  & 37.9(4.2)  & 0.682 & 17.99 & \cite{Blagoev_1994} \\
    (6s10s)\,$^1$S$_0$ & 458.19  & 377(51)  & 0.629 & 1.67 & \cite{Blagoev_1994} \\
    (6s11s)\,$^1$S$_0$ & 439.75  & 15.6(2.3)  & 0.619 & 39.67 & \cite{Blagoev_1994} \\
    (6s12s)\,$^1$S$_0$ & 422.74  & 33.6(5.0)  & 0.609 & 18.13 & \cite{Blagoev_1994} \\
    (6s13s)\,$^1$S$_0$ & 417.05  & 53.1(7.9)  & 0.606 & 11.41 & \cite{Blagoev_1994} \\    
    (6s14s)\,$^1$S$_0$ & 412.64  & 115(17)  & 0.603 & 5.25 & \cite{Blagoev_1994} \\    
    (6s15s)\,$^1$S$_0$ & 409.32  & 190.9(7.5)  & 0.601 & 3.15 & \cite{Blagoev_1994} \\    
    (6s16s)\,$^1$S$_0$ & 406.80 & 243.8(9.0)  & 0.600 & 2.46 & \cite{Blagoev_1994} \\    
    (6s17s)\,$^1$S$_0$ & 404.86  & 377(20)  & 0.598 & 1.59 & \cite{Blagoev_1994} \\
    (6p\textsuperscript{2})\,$^1$S$_0$ & 429.62  & 25.3(3.8)  & 0.613 & 24.24 & \cite{Blagoev_1994} \\
    (6p\textsuperscript{2})\,$^1$D$_2$ & 447.37  & 21.8(9)  & 0.623 & 28.58 & \cite{Blagoev_1994} \\
    (6s6d)\,$^1$D$_2$ & 666.96  & 35.2(1.0) & 0.706 & 20.04 & \cite{Blagoev_1994} \\
    (6s7d)\,$^1$D$_2$ & 518.42  & 49.8(2.0) & 0.655 & 13.15 & \cite{Blagoev_1994} \\
    (6s8d)\,$^1$D$_2$ & 468.66  & 466(70)  & 0.634 & 1.36 & \cite{Blagoev_1994} \\
    (6s9d)\,$^1$D$_2$ & 439.49  & 16.1(7)  & 0.619 & 38.43 & \cite{Blagoev_1994} \\
    (6s10d)\,$^1$D$_2$ & 428.54  & 57.4(4.1)  & 0.613 & 10.67 & \cite{Blagoev_1994} \\
    (6s11d)\,$^1$D$_2$ & 419.91  & 49.4(7.4)  & 0.608 & 12.30 & \cite{Blagoev_1994} \\
    (6s12d)\,$^1$D$_2$ & 414.80  & 153(23)  & 0.605 & 3.95 & \cite{Blagoev_1994} \\
    (6s13d)\,$^1$D$_2$ & 410.84  & 260.6(9.0)  & 0.602 & 2.31 & \cite{Blagoev_1994} \\
    (6s14d)\,$^1$D$_2$ & 407.91  & 363(12)  & 0.600 & 1.65 & \cite{Blagoev_1994} \\
    (6s15d)\,$^1$D$_2$ & 405.70  & 533(27)  & 0.599 & 1.12  & \cite{Blagoev_1994} \\
    \bottomrule
    \end{tabular}
    \smallskip
    \caption{    Transitions included in the sum over states for the $^1$S$_0$, $^3$P$_1$, and $^1$P$_1$ states of Yb. Lifetime uncertainties are given in parentheses when available. Negative wavelengths denote transitions to lower-lying states. $\beta$ is the branching ratio obtained from Eq.~(B1) and $\Gamma=\beta/\tau$.}
    \label{Tab: transitions 1S0}
\end{table}

We note that this approach is strictly valid only in the $LS$-coupling approximation, as we neglect mixing between different states.
Moreover, in the denominator of \refequ{RME and tau} we factor out the $|\langle L^{\prime\prime}||\textbf{d}||L^\prime \rangle|^2$ terms from the sum over all lower-lying states $|J^{\prime\prime}\rangle$ of \refequ{omega tilde}.
This is correct only if all the lower-lying states have the same $L$ quantum number. 
As we are considering higher-lying states with $L^\prime\leq2$, this approximation fails only when $L^\prime = 1$, for which we can have decays to states with $L^{\prime\prime} = 0$ and $L^{\prime\prime} = 2$.
This is the case of the $(6s7p)\,^1\text{P}_1$ and $(6s8p)\,^1\text{P}_1$ states, which are considered for computing the polarizability of the \groundstate ground state. 
Indeed, for these two states we observe a significant deviation between the RMEs extracted with the method above and those reported in the literature\mycite{Tang_2018}. 
As the transitions from the \groundstate state to both these states lie in the UV region ($\sim250\,\text{nm}$), their contribution to the overall ground state polarizability in the visible range is essentially a rigid offset and an inaccurate estimation of the corresponding RMEs could be easily corrected by including a tunable offset in the model\mycite{Hohn_2023}.

\section{EMPLOYED TRANSITIONS}
In Table~\ref{Tab: transitions 1S0}, we report the relevant properties of all the states involved in the polarizability calculations.
The branching ratio $\beta$ of the decay from a higher-lying $|n^{\prime}L^{\prime}S^{\prime}J^{\prime}\rangle$ state to the considered $|nLSJ\rangle$ level is obtained as\mycite{Martin_2013}:

\begin{align}
    \beta &= \tau\left(n^\prime J^\prime\right)\,\Gamma_{n^\prime J^\prime \rightarrow nJ}\\\nonumber
    &= \frac{\omega^3_{n^\prime J^\prime \rightarrow nJ}}{\tilde{\omega}^3_{n^\prime J^\prime}}
    \left(2J+1\right)\left(2L^\prime+1\right)
    \begin{Bmatrix}
        L & L^\prime & 1 \\
        J^\prime & J & S
    \end{Bmatrix}^2.
    \label{Eq: branching ratio}
\end{align}

\section{EXPERIMENTAL METHODS}\label{App: experiment}

A detailed description of our experimental setup and sequence can be found in Refs.\mycite{AbdelKarim_2025,MuziFalconi_2025}. 
In summary, our experiments start by directly loading a narrow-line five-beam MOT from a slowed atomic beam.
After 100\,ms of loading, the MOT is compressed reaching temperatures of  $\simeq15$\,\textmu K.
From the compressed MOT (cMOT), atoms are loaded in either a 1D optical tweezer array at 532\,nm or in an optical dipole trap (ODT) at the 759.3\,nm clock-magic wavelength.
In the tweezer array, we reach single-atom occupancy through red- or blue-detuned light-assisted collisions for \bosonYb and ${}^{171}\text{Yb}$, resulting in a $\simeq50\,\%$ and $\simeq90\,\%$ single-atom filling fraction.
Single atoms are imaged with high fidelity through fast fluorescence imaging on the \bluetransition transition\mycite{MuziFalconi_2025}.

The ODT has a waist of $\simeq13\,\text{\textmu m}$, with a maximum trap frequency $\omega_\perp/2\pi\simeq2.8\,$kHz along the tight directions.
To increase the capture volume of the ODT, we modulate the frequency of the RF signal
driving an AOM at a $\simeq20\,$kHz rate, resulting in an effective time-averaged harmonic potential of tunable width. 
Through this painting scheme, we get a fourfold improvement on the number of captured atoms, reaching $\sim10^5$ atoms for 100\,ms of MOT loading time.
After loading, we extinguish the painting and detect atoms either through absorption imaging or fast fluorescence on the \bluetransition transition.

In our setup, we reference all our laser sources to a single ULE cavity, employing a scanning transfer cavity lock\mycite{Forti_2026} to transfer its stability to the \bluetransition laser at 399\,nm.
This locking scheme does not require any atomic reference and provides a versatile and convenient solution for switching between ytterbium isotopes.

\begin{figure}[!t]  
    \centering
    \includegraphics[width=\columnwidth]{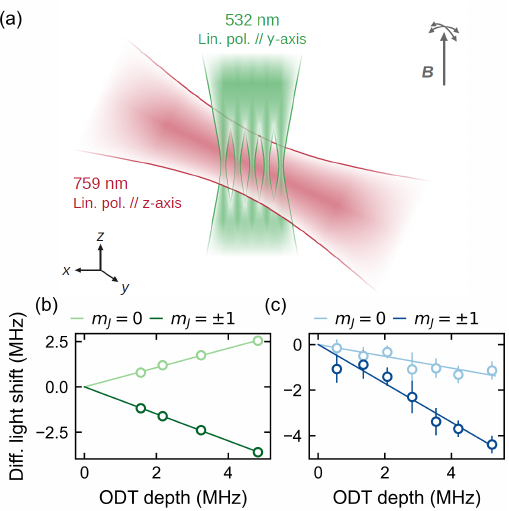}
    \caption{Blow-out spectroscopy measurements. (a) Sketch of the trapping beams geometry. Bottom: differential light shifts measurements at 759\,nm for the \greenstate [(b)] and \bluestate [(c)] states of ${}^{174}\text{Yb}$. Error bars represent standard errors on the resonance position fits. Solid lines are linear fits to the data, yielding the measured differential polarizabilities.}
    \label{Fig.A_setup}
\end{figure}

\subsection*{Blow-out spectroscopy measurements}
We measure differential polarizabilities between the \groundstate and \greenstate or \bluestate states through blow-out (i.e. loss) spectroscopy on the respective transition.
We show the geometry of the trapping beams in \reffig{A_setup}(a).
The tweezer array is aligned along the $x$-axis and is linearly polarized along the $y$-axis, while the ODT is mostly aligned with the $y$-axis, with a small $\sim7^\circ$ angle, and it is vertically polarized.
We use beams at 556\,nm and 399\,nm to perform blow-out spectroscopy on the \greentransition and \bluetransition transitions, respectively.
To address all $m_F$ states simultaneously, or to select specific transitions, we use spectroscopy beams aligned along different directions and with tunable polarization.  
Moreover, we independently rotate the magnetic field along all three directions to tune the angle $\theta$ between the trapping light polarization and the quantization axis. 
To this end, we employ three orthogonal pairs of bias coils as well as our high-field coils, aligned along the $z$-axis, reaching fields up to $\sim15\,$G in the $xy$ plane and several hundred gauss along the $z$ direction.
While frequency modulation of a double-pass AOM provides sufficient range to perform spectroscopic measurements of the \greentransition line, we scan the frequency of the 399\,nm imaging laser offset lock to access the $>10\,$MHz range required for the \bluetransition transition. 
After the blow-out pulse, we ramp the offset lock back to resonance for fast fluorescence imaging. 
We display two differential polarizability measurements at 759.3\,nm for the \greenstate and \bluestate state of \bosonYb in \reffig{A_setup}(b) and (c), respectively. 
The ODT depth for the ground state is estimated from the light intensity and the \groundstate polarizability model.

\section{LIFETIME TUNING PROCEDURE}\label{App: lifetimes tuning}
The lifetime tuning procedure is based on employing the lifetimes of higher-lying excited states as parameters to minimize the distance between the predicted and measured differential polarizability values. 
In this section, we provide additional details regarding this procedure, focusing on the choice and required number of tuned lifetimes. 

\begin{figure}[t!] 
    \centering
    \includegraphics[width=\columnwidth]{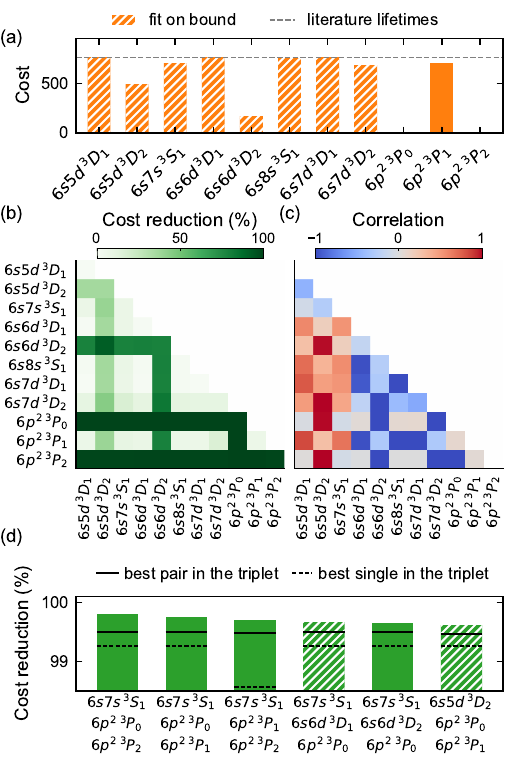}
    \caption{Lifetimes tuning procedure for the \greenstate state. (a) Cost of the minimization function when employing single lifetimes as parameters. The x-axis indicates the higher-lying state whose lifetime is being tuned and the diagonal bands denote that the optimal lifetime hits its uncertainty bound. (b) Cost reduction for pairwise tuning of lifetimes. (c) Correlation between different lifetimes when tuned in pairs. (d) Cost reduction for simultaneous tuning of three transitions. The dashed and solid lines indicate the cost reduction obtained when tuning one or two transitions in the triplet, respectively.}
    \label{Fig.A_tuning}
\end{figure}

We define the cost of the minimization function as the distance between the predicted and measured differential polarizability ratios (for \greenstate state) or values (for ${}^1\text{P}_1$), weighted by their uncertainty.
First, we apply a least-squares minimization using individual lifetimes as parameters and varying each of them within its reported uncertainty.
As commented in the main text, we assign larger bounds to the $(6p^2)\,^3\text{P}_{J}$ states, whose lifetimes have not been experimentally measured. 
As displayed in \reffig{A_tuning}(a) for the \greenstate state, the cost is greatly reduced by tuning specific lifetimes, while it is weakly sensitive to others.
We ascribe this to a combination of effects, including the diverse coupling strengths between the considered states, with stronger couplings leading to larger sensitivity of the cost function, the relative uncertainty of the lifetime values providing different effective tuning range, and the wavelength of the considered transitions.
For example, the large cost reduction resulting from tuning the $(6p^2)\,^3\text{P}_{0,2}$ states can be explained by the large uncertainty in their lifetime values, the broad nature of the transitions connecting them to the \greenstate state, and their near-UV wavelength, which effectively shifts the whole polarizability curve.
On the other hand, tuning the $(6p^2)\,^3\text{P}_{1}$ lifetime provides only a moderate cost reduction as the cost is dominated by the precise measurement of the $|m_J=0\rangle$ magic condition at 532\,nm, where $\Delta\alpha_0/\Delta\alpha_1\simeq0$. 
For $\pi$-polarized light, the ${}^3\text{P}_1\,|J=1,m_J=0\rangle$ state does not couple to higher-lying states with $J^\prime=1$ and tuning a $J^\prime=1$ transition therefore modifies only $\Delta\alpha_1$, which leaves the ratio unchanged where $\Delta\alpha_0\simeq0$.

All lifetimes besides those of the $(6p^2)\,^3\text{P}_{J}$ states saturate their minimization bounds, suggesting that further reduction of the cost can be obtained by increasing the number of tuned transitions. 
We therefore repeat the minimization procedure employing all possible lifetime pairs as parameters, and we identify the pairs providing the largest improvement to the model accuracy.
We report the reduction of the cost function, compared to the one evaluated with the literature values, and the correlation between all possible pairs in \reffig{A_tuning}(b,c).
In this case, the cost reduction is dominated by the individual lifetimes contribution, with the second parameter providing mostly corrections, for example by improving the agreement between the model and one specific constraint.
Moreover, in most pairs the two lifetimes are significantly correlated, with transitions with far apart or close wavelengths showing positive and negative correlations, respectively.
Based on the associated cost and the magnitude of the elements of the resulting covariance matrix, we identify the pairs providing the greatest improvements to the model accuracy.

We then evaluate the cost reduction when including a third transition.
As shown in \reffig{A_tuning}(d), adding a third transition reduces the overall cost, even though an appropriate choice of a single or a pair of lifetimes already provides the largest cost reduction.
Further, we explore the effects of including a fourth parameter in the minimization process, finding that this results in a poorly constrained model with very large uncertainty.
We therefore decide to employ three transitions in our minimization procedure, choosing them on the basis of the final value of the cost function. 
A lower bound on the number of tuned lifetimes can be deduced from the decomposition of the polarizability tensor.
Indeed, the lifetime of a given transition enters the polarizability calculation through the RME, which is the same for all irreducible polarizability components.
Therefore, each transition affects all components in a common way, depending on its $J$ and $J^\prime$ quantum numbers.
Tuning the scalar and tensor components independently, as needed for linearly polarized traps, therefore requires at least two higher-lying states with different $J^\prime$, while a third would be needed to also tune the vector component.

Indeed, we find that the three levels tuned for the \greenstate state all have different $J^\prime$ values ($J^\prime=0,1,2$), while we employ two states with $J^\prime =2$ and one with $J^\prime = 0$ for  ${}^1\text{P}_1$, which is not coupled to $J^\prime =1$ states.
In our case, we ascribe the advantages of including also a third state to its role for fine tuning of the polarizability curve and adjusting its shape and wavelength dependence when multiple constraints at different wavelengths are involved.

\section{GROUND-STATE POLARIZABILITY}\label{App: ground state}
\begin{figure}[!b]  
    \centering
    \includegraphics[width=\columnwidth]{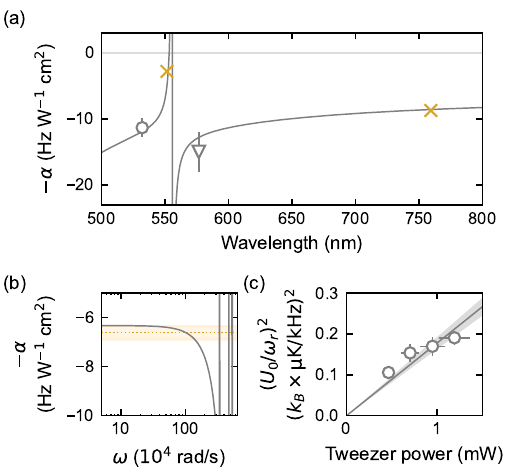}
    \caption{Ground state polarizability. (a) Model prediction for the \groundstate polarizability. The circular marker ($\circ$) indicates our measurement of the absolute ground state polarizability at 532\,nm, while the triangular marker ($\bigtriangledown$) refers to the measurement reported in Ref.\mycite{Hohn_2026} and yellow crosses ($\times$) represent theoretical predictions for the absolute polarizability at clock-magic wavelengths\mycite{Dzuba_2010}. (b) Model (grey solid line) and theoretical (dotted orange line)\mycite{Dzuba_2010} predictions for the static \groundstate polarizability. The shaded band represents the uncertainty in the theoretical value. (c) Absolute ground state polarizability measurement at 532\,nm obtained from the trap depth over trap frequency ratio in an optical tweezer trap (see text). Solid line is a linear fit to the data and the shaded area indicates the fit uncertainty. Horizontal error bars are obtained from the uncertainty in the power losses through all the optical components.}
    \label{Fig.A_gs}
\end{figure}
Our approach requires knowledge of the ground state polarizability $\alpha_{00}$, which we compute with our bare model employing the literature lifetime values without any tuning.
Indeed, the simple structure of the \groundstate state and the few levels involved in the sum over states make the calculation of the ground state polarizability significantly simpler than that of the ${}^{2S+1}\text{P}_1$ excited states.

We compare our predictions for $\alpha_{00}$ to a set of theoretical and experimental values, as shown in \reffig{A_gs}(a).
In particular, we verify that our model captures the zero-crossing at $\sim553.3\,\text{nm}$\mycite{Hohn_2023} and that it is compatible with an absolute polarizability measurement at $\sim576.6\,\text{nm}$\mycite{Hohn_2026}, as well as with theoretical predictions at clock-magic wavelengths\mycite{Dzuba_2010}.
We also find that the $\omega\to0$ limit of our predicted polarizability is compatible with theoretical predictions of the \groundstate static polarizability\mycite{Dzuba_2010}, as shown in \reffig{A_gs}(b).

\begin{figure}[!b] 
    \centering
    % \vspace *{-10pt}
    \includegraphics[width=\columnwidth]{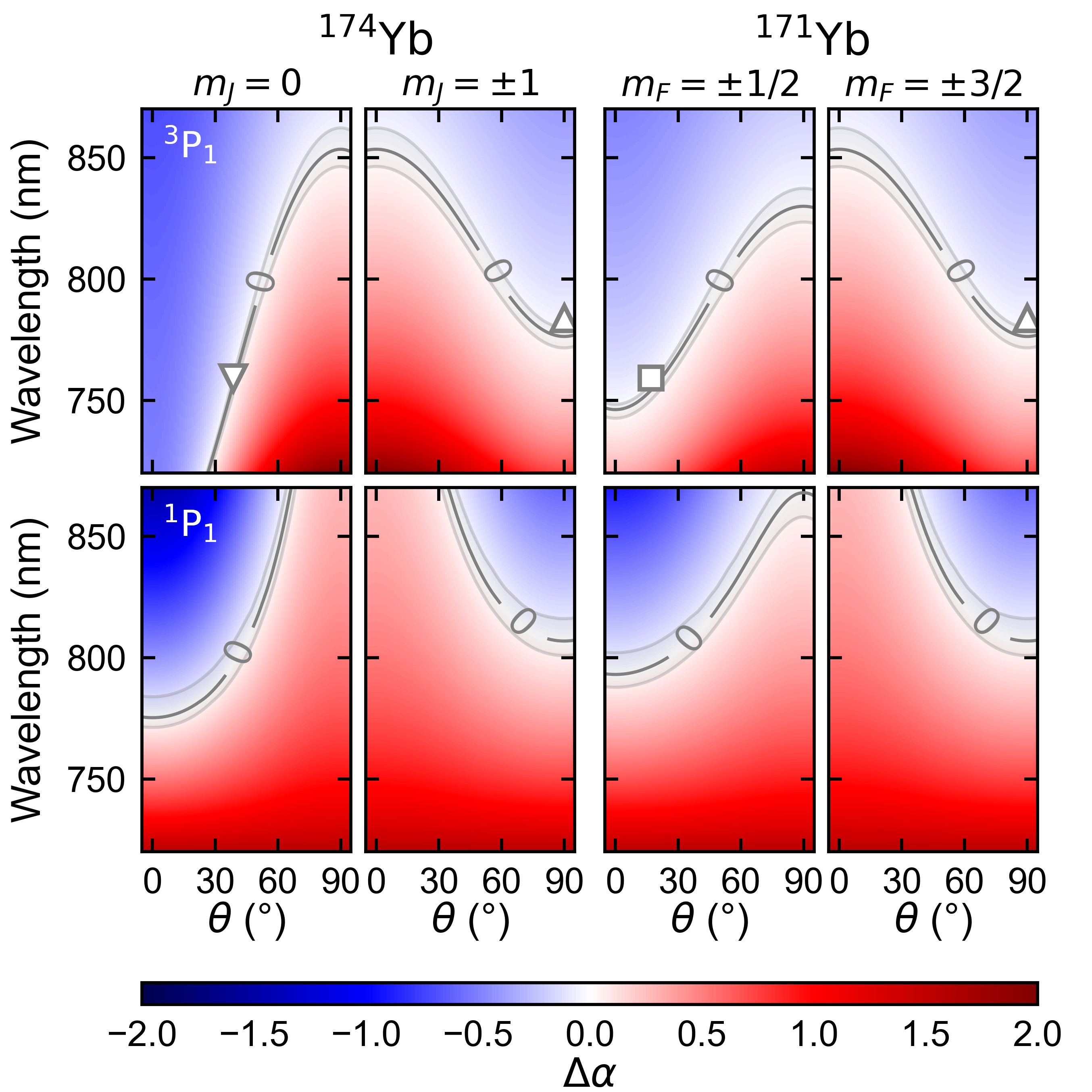}
    \caption{Angle tuning and magic trapping for \bosonYb (left) and \fermionYb (right) in the near-infrared region. We show the differential polarizability between the electronic ground state and the \greenstate (top row) and \bluestate (bottom row) states as a function of the angle $\theta$ between the quantization axis and the polarization direction of a linearly polarized trapping light in the near-infrared region. Different columns refer to different Zeeman sublevels.
    The grey lines and the shaded regions indicate the $\Delta\alpha = 0$ magic trapping condition and its uncertainty from our model. 
    Different markers indicate experimentally measured magic conditions: downward triangle ($\bigtriangledown$)\mycite{Hohn_2026}; upward triangles ($\bigtriangleup$)\mycite{Norcia_2023, Norcia_2024}; square ($\square$)\mycite{Lis_2023}.}
    % \vspace*{10pt}
    \label{Fig.A_NIR}
\end{figure}
\begin{figure*}[t!] 
    \centering
    \vspace{0pt}
    \includegraphics[width=1\textwidth]{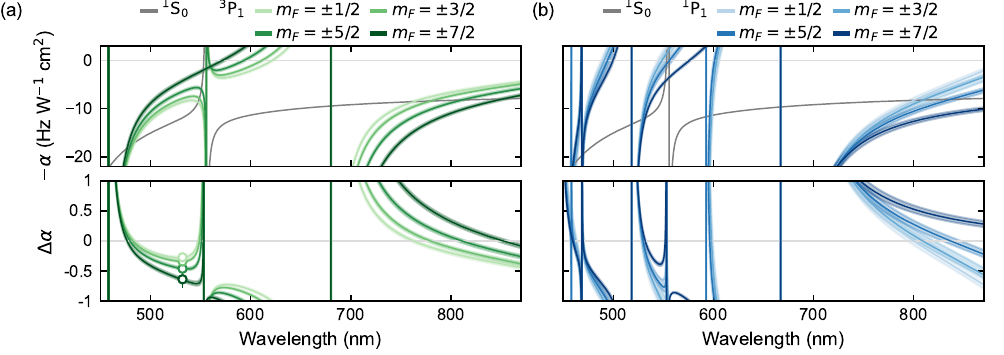}
    \caption{Polarizability of the \greenstate [(a)] and \bluestate [(b)] states of ${}^{173}\text{Yb}$. 
    Different colors denote different internal states, as indicated in the legend. 
    Markers indicate differential polarizability measurements obtained through blow-out spectroscopy in our experiment\mycite{AbdelKarim_2025}. Solid lines indicate the median of the predicted polarizabilities obtained by sampling the lifetime values from the minimization results and shaded bands represent the $68\%$-confidence interval of the model.}
    \label{Fig.A_173}
\end{figure*}
\subsection*{Absolute polarizability measurement}
To further verify the reliability of the ground state polarizability model, we employ the tweezer-based method introduced in Ref.\mycite{Bloch_2024} to directly measure the ground state polarizability at 532\,nm.
This relies on a combined trap depth and trap frequency measurement, in order to rule out the uncertainty related to the waist of optical tweezer traps.
We measure trap frequencies through parametric heating spectroscopy and the trap depth with the tweezer movement scheme described in  Ref.\mycite{Bloch_2024}. 
For simplicity, we perform these experiments with a single optical tweezer, which we accelerate up to a tunable velocity $v$ before stopping suddenly.
The probability of retaining the atom after such acceleration sequence yields the trap depth. 
Once both the radial trap frequency and depth are known for a given power $P$, we can express the ground state polarizability as\mycite{Bloch_2024}:
\begin{equation}
    \alpha_{00} = \left( \frac{U_0}{ \omega_r} \right)^2 \frac{4\pi c\varepsilon_0}{mP} 
\end{equation}
where $m$ is the ytterbium atom mass, $U_0$ is the trap depth and $\omega_r/(2\pi)$ is the radial trap frequency. 
By measuring the $\left( U_0/\omega_r\right)^2$ ratio as a function of trap power it is therefore possible to extract the absolute polarizability value $\alpha$, as displayed in \reffig{A_gs}(c).
With this approach, we find ${\alpha_{00}(532\,\text{nm}) = 11.3(1.4)\,\text{Hz/W\,cm}^2}$.
We note that, while this method is free from waist-calibration errors, it still requires precise knowledge of the absolute power reaching the atoms.
We estimate this by considering the losses through the optical components of our setup, including the microscope objective, whose aperture partially cuts the large tweezer beam.

\section{ADDITIONAL FINDINGS}\label{App: extra}
In this section, we report some additional findings regarding differential polarizabilities in the near-infrared region as well as polarizability predictions for ${}^{173}\text{Yb}$.

\subsection{Angle dependence of differential polarizabilities}
\reffig{A_NIR} shows the differential polarizability of both the ${}^{2S+1}\text{P}_1$ states of \bosonYb and \fermionYb as a function of the angle $\theta$ in the 720--870\,nm range.
As discussed in the main text, this wavelength range enables multiple magic-trapping conditions.

In particular, while magic wavelengths are often specific to a single optical transition, angle tuning in the near-infrared region enables multiple magic conditions with a single wavelength, albeit not simultaneously.
From an experimental point of view, this results in great flexibility in the implementation of cooling and imaging schemes, which would otherwise be limited once the trapping wavelength has been chosen.
Even more, different schemes could be implemented within the same experimental sequence, as the trapping wavelength can be rendered magic for either the \greenstate or the \bluestate states through a simple rotation of an external magnetic field or a waveplate. 
Focusing on \fermionYb tweezer or lattice experiments, we envision a sequence where a non-magic wavelength is employed to facilitate single-site near-deterministic loading through blue-detuned light-assisted collisions on the \greentransition transition\mycite{Grunzweig_2010,Jenkins_2022}, after which the same trapping wavelength is rendered magic for specific magnetic sublevels of the \greenstate and \bluestate states in different stages of the experiment, for example to enhance cooling efficiency and subsequently improve imaging performance.
This approach could be applied to alternate magic trapping between the \greenstate and the \bluestate state, strongly benefiting repeated microsecond-scale imaging schemes, with interleaved sub-millisecond recooling\mycite{MuziFalconi_2025}.
We also comment that for all wavelengths shorter than the magic one, which also depends on the polarization, the \bluestate state is more confined than the electronic ground state, as indicated by $\Delta\alpha>0$ in \reffig{A_NIR}.
This suggests that all these wavelengths could be favorable for fast imaging on the \bluetransition transition, for which we do not expect magic conditions to be a crucial requirement, as long as the excited \bluestate state is deeply confined. 

% \vspace*{10pt}
\subsection{Ytterbium-173}
While we have not focused on \SUNYb due to the lack of differential polarizability measurements for wavelengths other than 532\,nm, our model can still predict the polarizabilities of this isotope.
We report the predicted curves in \reffig{A_173} for both the \greenstate and \bluestate states.

In this case, results are qualitatively similar to the other two isotopes and the sign change of the differential polarizability in the near-infrared region indicates that also in this case magic trapping conditions can be achieved with angle tuning. 
However, the different Clebsch--Gordan coefficients between sublevels lead to a narrower window of wavelengths where magic conditions can be achieved, just as the $|F=3/2,m_F = \pm1/2\rangle$ states of \fermionYb have a smaller tuning range compared to the $|J=1,m_J = 0\rangle$ state of ${}^{174}\text{Yb}$.

\bibliographystyle{apsrev4-1_ourstyle}
\bibliography{polariz_bibliography}

@article{Ma_2023,
  author = {Ma, Shuo and Liu, Genyue and Peng, Pai and Zhang, Bichen and Jandura, Sven and Claes, Jahan and Burgers, Alex P. and Pupillo, Guido and Puri, Shruti and Thompson, Jeff D.},
  doi = {10.1038/s41586-023-06438-1},
  journal = {Nature},
  number = {7982},
  pages = {279--284},
  title = {High-fidelity gates and mid-circuit erasure conversion in an atomic qubit},
  url = {https://doi.org/10.1038/s41586-023-06438-1},
  volume = {622},
  year = {2023}
}

@article{Blagoev_1994,
  author = {Blagoev, K. B. and Komarovskii, V. A.},
  title = {Lifetimes of Levels of Neutral and Singly Ionized Lanthanide Atoms},
  journal = {Atomic Data and Nuclear Data Tables},
  volume = {56},
  number = {1},
  pages = {1-40},
  year = {1994},
  issn = {0092-640X},
  doi = {https://doi.org/10.1006/adnd.1994.1001},
  url = {https://www.sciencedirect.com/science/article/pii/S0092640X84710011}
}

@article{Hohn_2026,
  title = {Determining the ${}^3\text{P}_0$ Excited-State Tune-Out Wavelength of $^{174}$Yb in a Triple-Magic Lattice},
  author = {H\"ohn, Tim O. and Villela, Ren\'e A. and Zu, Er and Bezzo, Leonardo and Kroeze, Ronen M. and Aidelsburger, Monika},
  journal = {PRX Quantum},
  volume = {7},
  issue = {1},
  pages = {010303},
  numpages = {8},
  year = {2026},
  month = {Jan},
  publisher = {American Physical Society},
  doi = {10.1103/32q9-j82c},
  url = {https://link.aps.org/doi/10.1103/32q9-j82c}
}

@article{Kroeze_2025,
  title = {Isotope-agnostic motional ground-state cooling of neutral Yb atoms},
  author = {Kroeze, Ronen M. and Villela, Ren{\'e} A. and Zu, Er and H{\"o}hn, Tim O. and Aidelsburger, Monika},
  journal = {Phys. Rev. Res.},
  volume = {7},
  issue = {4},
  pages = {L042061},
  numpages = {7},
  year = {2025},
  month = {Dec},
  publisher = {American Physical Society},
  doi = {10.1103/dts5-kxsx},
  url = {https://link.aps.org/doi/10.1103/dts5-kxsx}
}

@article{Lis_2023,
  title = {Midcircuit Operations Using the omg Architecture in Neutral Atom Arrays},
  author = {Lis, Joanna W. and Senoo, Aruku and McGrew, William F. and R\"onchen, Felix and Jenkins, Alec and Kaufman, Adam M.},
  journal = {Phys. Rev. X},
  volume = {13},
  issue = {4},
  pages = {041035},
  numpages = {22},
  year = {2023},
  month = {Nov},
  publisher = {American Physical Society},
  doi = {10.1103/PhysRevX.13.041035},
  url = {https://link.aps.org/doi/10.1103/PhysRevX.13.041035}
}

@article{Saskin_2019,
  title = {Narrow-Line Cooling and Imaging of Ytterbium Atoms in an Optical Tweezer Array},
  author = {Saskin, S. and Wilson, J. T. and Grinkemeyer, B. and Thompson, J. D.},
  journal = {Phys. Rev. Lett.},
  volume = {122},
  issue = {14},
  pages = {143002},
  numpages = {6},
  year = {2019},
  month = {Apr},
  publisher = {American Physical Society},
  doi = {10.1103/PhysRevLett.122.143002},
  url = {https://link.aps.org/doi/10.1103/PhysRevLett.122.143002}
}

@article{Ma_2022,
  title = {Universal Gate Operations on Nuclear Spin Qubits in an Optical Tweezer Array of $^{171}\mathrm{Yb}$ Atoms},
  author = {Ma, Shuo and Burgers, Alex P. and Liu, Genyue and Wilson, Jack and Zhang, Bichen and Thompson, Jeff D.},
  journal = {Phys. Rev. X},
  volume = {12},
  issue = {2},
  pages = {021028},
  numpages = {12},
  year = {2022},
  month = {May},
  publisher = {American Physical Society},
  doi = {10.1103/PhysRevX.12.021028},
  url = {https://link.aps.org/doi/10.1103/PhysRevX.12.021028}
}

@article{Jenkins_2022,
  title = {Ytterbium Nuclear-Spin Qubits in an Optical Tweezer Array},
  author = {Jenkins, Alec and Lis, Joanna W. and Senoo, Aruku and McGrew, William F. and Kaufman, Adam M.},
  journal = {Phys. Rev. X},
  volume = {12},
  issue = {2},
  pages = {021027},
  numpages = {21},
  year = {2022},
  month = {May},
  publisher = {American Physical Society},
  doi = {10.1103/PhysRevX.12.021027},
  url = {https://link.aps.org/doi/10.1103/PhysRevX.12.021027}
}

@article{Kaufman_2021,
	author = {Kaufman, Adam M. and Ni, Kang-Kuen},
	doi = {10.1038/s41567-021-01357-2},
	journal = {Nat. Phys.},
	number = {12},
	pages = {1324--1333},
	title = {Quantum science with optical tweezer arrays of ultracold atoms and molecules},
	url = {https://doi.org/10.1038/s41567-021-01357-2},
	volume = {17},
	year = {2021}
}

@article{Gross_2017,
author = {Christian Gross  and Immanuel Bloch},
title = {Quantum simulations with ultracold atoms in optical lattices},
journal = {Science},
volume = {357},
number = {6355},
pages = {995-1001},
year = {2017},
doi = {10.1126/science.aal3837},
URL = {https://www.science.org/doi/abs/10.1126/science.aal3837}
}

@article{Muniz_2025,
  title = {Repeated Ancilla Reuse for Logical Computation on a Neutral Atom Quantum Computer},
  author = {Muniz, J. A. and Crow, D. and Kim, H. and Kindem, J. M. and Cairncross, W. B. and Ryou, A. and Bohdanowicz, T. C. and Chen, C.-A. and Ji, Y. and Jones, A. M. W. and others},
  journal = {Phys. Rev. X},
  volume = {15},
  issue = {4},
  pages = {041040},
  numpages = {16},
  year = {2025},
  month = {Dec},
  publisher = {American Physical Society},
  doi = {10.1103/v7ny-fg31},
  url = {https://link.aps.org/doi/10.1103/v7ny-fg31}
}

@article{Norcia_2023,
  title = {Midcircuit Qubit Measurement and Rearrangement in a $^{171}\mathrm{Yb}$ Atomic Array},
  author = {Norcia, M. A. and Cairncross, W. B. and Barnes, K. and Battaglino, P. and Brown, A. and Brown, M. O. and Cassella, K. and Chen, C.-A. and Coxe, R. and Crow, D. and others},
  journal = {Phys. Rev. X},
  volume = {13},
  issue = {4},
  pages = {041034},
  numpages = {12},
  year = {2023},
  month = {Nov},
  publisher = {American Physical Society},
  doi = {10.1103/PhysRevX.13.041034},
  url = {https://link.aps.org/doi/10.1103/PhysRevX.13.041034}
}

@article{Hofrichter_2016,
  title = {Direct Probing of the Mott Crossover in the $\mathrm{SU}(N)$ Fermi-Hubbard Model},
  author = {Hofrichter, Christian and Riegger, Luis and Scazza, Francesco and H\"ofer, Moritz and Fernandes, Diogo Rio and Bloch, Immanuel and F\"olling, Simon},
  journal = {Phys. Rev. X},
  volume = {6},
  issue = {2},
  pages = {021030},
  numpages = {8},
  year = {2016},
  month = {Jun},
  publisher = {American Physical Society},
  doi = {10.1103/PhysRevX.6.021030},
  url = {https://link.aps.org/doi/10.1103/PhysRevX.6.021030}
}

@article{Riegger_2018,
  title = {Localized Magnetic Moments with Tunable Spin Exchange in a Gas of Ultracold Fermions},
  author = {Riegger, L. and Darkwah Oppong, N. and H\"ofer, M. and Fernandes, D. R. and Bloch, I. and F\"olling, S.},
  journal = {Phys. Rev. Lett.},
  volume = {120},
  issue = {14},
  pages = {143601},
  numpages = {5},
  year = {2018},
  month = {Apr},
  publisher = {American Physical Society},
  doi = {10.1103/PhysRevLett.120.143601},
  url = {https://link.aps.org/doi/10.1103/PhysRevLett.120.143601}
}

@article{AbdelKarim_2025,
	doi = {10.1088/2058-9565/adf7cf},
	url = {https://dx.doi.org/10.1088/2058-9565/adf7cf},
	year = {2025},
	month = {aug},
	publisher = {IOP Publishing},
	volume = {10},
	number = {4},
	pages = {045019},
	author = {Abdel Karim, O and Muzi Falconi, A and Panza, R and Liu, W and Scazza, F},
	title = {Single-atom imaging of \textsuperscript{173}{Y}b in optical tweezers loaded by a five-beam magneto-optical trap},
	journal = {Quantum Science and Technology},
}

@article{MuziFalconi_2025,
  title = {Microsecond-Scale High-Survival and Number-Resolved Detection of Ytterbium Atom Arrays},
  author = {Muzi Falconi, A. and Panza, R. and Sbernardori, S. and Forti, R. and Klemt, R. and Abdel Karim, O. and Marinelli, M. and Scazza, F.},
  journal = {Phys. Rev. Lett.},
  volume = {135},
  issue = {20},
  pages = {203402},
  numpages = {9},
  year = {2025},
  month = {Nov},
  publisher = {American Physical Society},
  doi = {10.1103/n3bg-7yw7},
  url = {https://link.aps.org/doi/10.1103/n3bg-7yw7}
}

@article{Bloch_2024,
  title = {Anisotropic polarizability of Dy at 532 nm on the intercombination transition},
  author = {Bloch, Damien and Hofer, Britton and Cohen, Sam R. and Lepers, Maxence and Browaeys, Antoine and Ferrier-Barbut, Igor},
  journal = {Phys. Rev. A},
  volume = {110},
  issue = {3},
  pages = {033103},
  numpages = {10},
  year = {2024},
  month = {Sep},
  publisher = {American Physical Society},
  doi = {10.1103/PhysRevA.110.033103},
  url = {https://link.aps.org/doi/10.1103/PhysRevA.110.033103}
}

@article{Grimm_2000,
title = {Optical Dipole Traps for Neutral Atoms},
editor = {Benjamin Bederson and Herbert Walther},
series = {Advances In Atomic, Molecular, and Optical Physics},
publisher = {Academic Press},
volume = {42},
pages = {95-170},
year = {2000},
issn = {1049-250X},
doi = {https://doi.org/10.1016/S1049-250X(08)60186-X},
url = {https://www.sciencedirect.com/science/article/pii/S1049250X0860186X},
author = {Rudolf Grimm and Matthias Weidemüller and Yurii B. Ovchinnikov}
}

@misc{Steck_2011,
  author = {D. A. Steck},
  title = {Quantum and Atom Optics},
  howpublished = {\url{http://steck.us/teaching}},
  year = {2011},
  note = {Revision 0.5.11, 28 February 2011}
}

@article{LeKien_2013,
  title={Dynamical polarizability of atoms in arbitrary light fields: general theory and application to cesium},
  author={Le Kien, Fam and Schneeweiss, Philipp and Rauschenbeutel, Arno},
  journal={EPJ D},
  volume={67},
  number={5},
  pages={92},
  year={2013},
  publisher={Springer},
  url = {https://link.springer.com/article/10.1140/epjd/e2013-30729-x}
}

@article{Amaricci_2025,
  title = {Engineering the Kondo impurity problem with alkaline-earth-atom arrays},
  author = {Amaricci, A. and Richaud, A. and Capone, M. and Darkwah Oppong, N. and Scazza, F.},
  journal = {Phys. Rev. A},
  volume = {112},
  issue = {4},
  pages = {043301},
  numpages = {14},
  year = {2025},
  month = {Oct},
  publisher = {American Physical Society},
  doi = {10.1103/m7l3-y2f8},
  url = {https://link.aps.org/doi/10.1103/m7l3-y2f8}
}

@article{Covey_2019,
  title = {2000-Times Repeated Imaging of Strontium Atoms in Clock-Magic Tweezer Arrays},
  author = {Covey, Jacob P. and Madjarov, Ivaylo S. and Cooper, Alexandre and Endres, Manuel},
  journal = {Phys. Rev. Lett.},
  volume = {122},
  issue = {17},
  pages = {173201},
  numpages = {6},
  year = {2019},
  month = {May},
  publisher = {American Physical Society},
  doi = {10.1103/PhysRevLett.122.173201},
  url = {https://link.aps.org/doi/10.1103/PhysRevLett.122.173201}
}

@article{Yamamoto_2016,
doi = {10.1088/1367-2630/18/2/023016},
url = {https://dx.doi.org/10.1088/1367-2630/18/2/023016},
year = {2016},
month = {feb},
publisher = {IOP Publishing},
volume = {18},
number = {2},
pages = {023016},
author = {Yamamoto, Ryuta and Kobayashi, Jun and Kuno, Takuma and Kato, Kohei and Takahashi, Yoshiro},
title = {An ytterbium quantum gas microscope with narrow-line laser cooling},
journal = {New J. Phys.},
}

@article{Darkwah_2022,
  title = {Probing Transport and Slow Relaxation in the Mass-Imbalanced Fermi-Hubbard Model},
  author = {Darkwah Oppong, N. and Pasqualetti, G. and Bettermann, O. and Zechmann, P. and Knap, M. and Bloch, I. and F\"olling, S.},
  journal = {Phys. Rev. X},
  volume = {12},
  issue = {3},
  pages = {031026},
  numpages = {8},
  year = {2022},
  month = {Aug},
  publisher = {American Physical Society},
  doi = {10.1103/PhysRevX.12.031026},
  url = {https://link.aps.org/doi/10.1103/PhysRevX.12.031026}
}

@article{Daley_2008,
  title = {Quantum Computing with Alkaline-Earth-Metal Atoms},
  author = {Daley, Andrew J. and Boyd, Martin M. and Ye, Jun and Zoller, Peter},
  journal = {Phys. Rev. Lett.},
  volume = {101},
  issue = {17},
  pages = {170504},
  numpages = {4},
  year = {2008},
  month = {Oct},
  publisher = {American Physical Society},
  doi = {10.1103/PhysRevLett.101.170504},
  url = {https://link.aps.org/doi/10.1103/PhysRevLett.101.170504}
}

@article{Cooper_2018,
  title = {Alkaline-Earth Atoms in Optical Tweezers},
  author = {Cooper, Alexandre and Covey, Jacob P. and Madjarov, Ivaylo S. and Porsev, Sergey G. and Safronova, Marianna S. and Endres, Manuel},
  journal = {Phys. Rev. X},
  volume = {8},
  issue = {4},
  pages = {041055},
  numpages = {19},
  year = {2018},
  month = {Dec},
  publisher = {American Physical Society},
  doi = {10.1103/PhysRevX.8.041055},
  url = {https://link.aps.org/doi/10.1103/PhysRevX.8.041055}
}

@article{Gorshkov_2010,
  title = {Two-orbital SU(N) magnetism with ultracold alkaline-earth atoms},
  author = {Gorshkov, A. V. and Hermele, M. and Gurarie, V. and Xu, C. and Julienne, P. S. and Ye, J. and Zoller, P. and Demler, E. and Lukin, M. D. and Rey, A. M.},
  journal = {Nat. Phys.},
  volume = {6},
  issue = {4},
  pages = {289--295},
  year = {2010},
  url = {https://www.nature.com/articles/nphys1535}
}

@article{Ludlow_2015,
  title = {Optical atomic clocks},
  author = {Ludlow, Andrew D. and Boyd, Martin M. and Ye, Jun and Peik, E. and Schmidt, P. O.},
  journal = {Rev. Mod. Phys.},
  volume = {87},
  issue = {2},
  pages = {637--701},
  numpages = {65},
  year = {2015},
  month = {Jun},
  publisher = {American Physical Society},
  doi = {10.1103/RevModPhys.87.637},
  url = {https://link.aps.org/doi/10.1103/RevModPhys.87.637}
}

@article{Grun_2024,
  title = {Optical Tweezer Arrays of Erbium Atoms},
  author = {Gr\"un, D. S. and White, S. J. M. and Ortu, A. and Di Carli, A. and Edri, H. and Lepers, M. and Mark, M. J. and Ferlaino, F.},
  journal = {Phys. Rev. Lett.},
  volume = {133},
  issue = {22},
  pages = {223402},
  numpages = {7},
  year = {2024},
  month = {Nov},
  publisher = {American Physical Society},
  doi = {10.1103/PhysRevLett.133.223402},
  url = {https://link.aps.org/doi/10.1103/PhysRevLett.133.223402}
}

@article{Tao_2024,
  title = {High-Fidelity Detection of Large-Scale Atom Arrays in an Optical Lattice},
  author = {Tao, Renhao and Ammenwerth, Maximilian and Gyger, Flavien and Bloch, Immanuel and Zeiher, Johannes},
  journal = {Phys. Rev. Lett.},
  volume = {133},
  issue = {1},
  pages = {013401},
  numpages = {7},
  year = {2024},
  month = {Jul},
  publisher = {American Physical Society},
  doi = {10.1103/PhysRevLett.133.013401},
  url = {https://link.aps.org/doi/10.1103/PhysRevLett.133.013401}
}

@article{Altman_2021,
  title = {Quantum Simulators: Architectures and Opportunities},
  author = {Altman, Ehud and Brown, Kenneth R. and Carleo, Giuseppe and Carr, Lincoln D. and Demler, Eugene and Chin, Cheng and DeMarco, Brian and Economou, Sophia E. and Eriksson, Mark A. and Fu, Kai-Mei C. and others},
  journal = {PRX Quantum},
  volume = {2},
  issue = {1},
  pages = {017003},
  numpages = {19},
  year = {2021},
  month = {Feb},
  publisher = {American Physical Society},
  doi = {10.1103/PRXQuantum.2.017003},
  url = {https://link.aps.org/doi/10.1103/PRXQuantum.2.017003}
}

@online{AtomTwinGitHub,
    title = {AtomTwin.jl, version 2.1, University of Strasbourg, 2026},
    howpublished = {\url{https://github.com/aQCess/AtomTwin.jl}},   
}

@article{Saffman_2016,
  author = {Saffman, M.},
  title={Quantum computing with atomic qubits and Rydberg interactions: progress and challenges},
  journal={J. Phys. B},
  volume={49},
  number={20},
  pages={202001},
  year={2016},
  publisher={IOP Publishing},
  url = {https://iopscience.iop.org/article/10.1088/0953-4075/49/20/202001/meta}
}

@article{Pagano_2019,
	author = {Pagano, Guido and Scazza, Francesco and Foss-Feig, Michael},
	doi = {10.1002/qute.201800067},
	journal = {Adv. Quantum Tech.},
	pages = {1800067},
	title = {Fast and Scalable Quantum Information Processing with Two-Electron Atoms in Optical Tweezer Arrays},
	url = {https://onlinelibrary.wiley.com/doi/abs/10.1002/qute.201800067},
	volume = {2},
	year = {2019}
}

@article{Ye_2008,
author = {Jun Ye  and H. J. Kimble and Hidetoshi Katori },
title = {Quantum State Engineering and Precision Metrology Using State-Insensitive Light Traps},
journal = {Science},
volume = {320},
number = {5884},
pages = {1734-1738},
year = {2008},
doi = {10.1126/science.1148259},
URL = {https://www.science.org/doi/abs/10.1126/science.1148259}
}

@article{Lundblad_2010,
  title = {Experimental observation of magic-wavelength behavior of $^{87}\mathrm{Rb}$ atoms in an optical lattice},
  author = {Lundblad, N. and Schlosser, M. and Porto, J. V.},
  journal = {Phys. Rev. A},
  volume = {81},
  issue = {3},
  pages = {031611(R)},
  numpages = {3},
  year = {2010},
  month = {Mar},
  publisher = {American Physical Society},
  doi = {10.1103/PhysRevA.81.031611},
  url = {https://link.aps.org/doi/10.1103/PhysRevA.81.031611}
}

@article{McKeever_2003,
  title = {State-Insensitive Cooling and Trapping of Single Atoms in an Optical Cavity},
  author = {McKeever, J. and Buck, J. R. and Boozer, A. D. and Kuzmich, A. and N{\"a}gerl, H.-C. and Stamper-Kurn, D. M. and Kimble, H. J.},
  journal = {Phys. Rev. Lett.},
  volume = {90},
  issue = {13},
  pages = {133602},
  numpages = {4},
  year = {2003},
  month = {Apr},
  publisher = {American Physical Society},
  doi = {10.1103/PhysRevLett.90.133602},
  url = {https://link.aps.org/doi/10.1103/PhysRevLett.90.133602}
}

@article{Aliyu_2021,
  title = {${\mathrm{D}}_{1}$ magic wavelength tweezers for scaling atom arrays},
  author = {Aliyu, Mohammad Mujahid and Zhao, Luheng and Quek, Xiu Quan and Yellapragada, Krishna Chaitanya and Loh, Huanqian},
  journal = {Phys. Rev. Res.},
  volume = {3},
  issue = {4},
  pages = {043059},
  numpages = {8},
  year = {2021},
  month = {Oct},
  publisher = {American Physical Society},
  doi = {10.1103/PhysRevResearch.3.043059},
  url = {https://link.aps.org/doi/10.1103/PhysRevResearch.3.043059}
}

@misc{Forti_2026,
  title={Long-term laser frequency stabilization with an FPGA-controlled scanning cavity},
  author={Forti, R and Panza, R and Muzi Falconi, A and Sbernardori, S and Vard{\'e}, A and Marinelli, M and Carini, A and Scazza, F},
  archivePrefix={arXiv},
  year={2026},
  eprint = {2606.09720}
}

@article{Ammenwerth_2025,
  title = {Realization of a Fast Triple-Magic All-Optical Qutrit in $^{88}\mathrm{Sr}$},
  author = {Ammenwerth, Maximilian and Timme, Hendrik and Gyger, Flavien and Tao, Renhao and Bloch, Immanuel and Zeiher, Johannes},
  journal = {Phys. Rev. Lett.},
  volume = {135},
  issue = {14},
  pages = {143401},
  numpages = {8},
  year = {2025},
  month = {Oct},
  publisher = {American Physical Society},
  doi = {10.1103/4kdl-xcwz},
  url = {https://link.aps.org/doi/10.1103/4kdl-xcwz}
}

@article{Nakamura_2024,
  title = {Hybrid Atom Tweezer Array of Nuclear Spin and Optical Clock Qubits},
  author = {Nakamura, Yuma and Kusano, Toshi and Yokoyama, Rei and Saito, Keito and Higashi, Koichiro and Ozawa, Naoya and Takano, Tetsushi and Takasu, Yosuke and Takahashi, Yoshiro},
  journal = {Phys. Rev. X},
  volume = {14},
  issue = {4},
  pages = {041062},
  numpages = {14},
  year = {2024},
  month = {Dec},
  publisher = {American Physical Society},
  doi = {10.1103/PhysRevX.14.041062},
  url = {https://link.aps.org/doi/10.1103/PhysRevX.14.041062}
}

@article{Heinz_2020,
  title = {State-Dependent Optical Lattices for the Strontium Optical Qubit},
  author = {Heinz, A. and Park, A. J. and {\ifmmode \check{S}\else \v{S}\fi{}}anti{\ifmmode \acute{c}\else \'{c}\fi{}}, N. and Trautmann, J. and Porsev, S. G. and Safronova, M. S. and Bloch, I. and Blatt, S.},
  journal = {Phys. Rev. Lett.},
  volume = {124},
  issue = {20},
  pages = {203201},
  numpages = {7},
  year = {2020},
  month = {May},
  publisher = {American Physical Society},
  doi = {10.1103/PhysRevLett.124.203201},
  url = {https://link.aps.org/doi/10.1103/PhysRevLett.124.203201}
}

@article{Unnikrishnan_2024,
  title = {Coherent Control of the Fine-Structure Qubit in a Single Alkaline-Earth Atom},
  author = {Unnikrishnan, G. and Ilzh{\"o}fer, P. and Scholz, A. and H{\"o}lzl, C. and G{\"o}tzelmann, A. and Gupta, R. K. and Zhao, J. and Krauter, J. and Weber, S. and Makki, N. and B{\"u}chler, H. P. and Pfau, T. and Meinert, F.},
  journal = {Phys. Rev. Lett.},
  volume = {132},
  issue = {15},
  pages = {150606},
  numpages = {6},
  year = {2024},
  month = {Apr},
  publisher = {American Physical Society},
  doi = {10.1103/PhysRevLett.132.150606},
  url = {https://link.aps.org/doi/10.1103/PhysRevLett.132.150606}
}

@article{Senoo_2026,
  title={High-fidelity entanglement and coherent multi-qubit mapping in an atom array},
  author={Senoo, Aruku and Baumg{\"a}rtner, Alexander and Lis, Joanna W and Vaidya, Gaurav M and Zeng, Zhongda and Giudici, Giuliano and Pichler, Hannes and Kaufman, Adam M},
  journal={Nature Physics},
  volume={22},
  number={6},
  pages={903--909},
  year={2026},
  publisher={Nature Publishing Group},
  url = {https://www.nature.com/articles/s41567-026-03258-8}
}

@article{Norcia_2018,
  title = {Microscopic Control and Detection of Ultracold Strontium in Optical-Tweezer Arrays},
  author = {Norcia, M. A. and Young, A. W. and Kaufman, A. M.},
  journal = {Phys. Rev. X},
  volume = {8},
  issue = {4},
  pages = {041054},
  numpages = {14},
  year = {2018},
  month = {Dec},
  publisher = {American Physical Society},
  doi = {10.1103/PhysRevX.8.041054},
  url = {https://link.aps.org/doi/10.1103/PhysRevX.8.041054}
}

@article{Hohn_2023,
  title = {State-dependent potentials for the $^{1}S_{0}$ and $^{3}P_{0}$ clock states of neutral ytterbium atoms},
  author = {H\"ohn, Tim O. and Staub, Etienne and Brochier, Guillaume and Darkwah Oppong, Nelson and Aidelsburger, Monika},
  journal = {Phys. Rev. A},
  volume = {108},
  issue = {5},
  pages = {053325},
  numpages = {16},
  year = {2023},
  month = {Nov},
  publisher = {American Physical Society},
  doi = {10.1103/PhysRevA.108.053325},
  url = {https://link.aps.org/doi/10.1103/PhysRevA.108.053325}
}

@article{Zhang_2026,
  title={Logical qubits with erasure conversion using metastable neutral atoms},
  author={Zhang, Bichen and Liu, Genyue and Bornet, Guillaume and Horvath, Sebastian P and Peng, Pai and Ma, Shuo and Huang, Shilin and Puri, Shruti and Thompson, Jeff D},
  journal={Nature Physics},
  volume={22},
  number={6},
  pages={910--916},
  year={2026},
  publisher={Nature Publishing Group},
  url = {https://www.nature.com/articles/s41567-026-03309-0}
}

@article{Mitroy_2010,
  title={Theory and applications of atomic and ionic polarizabilities},
  author={Mitroy, James and Safronova, Marianna S and Clark, Charles W},
  journal={J. Phys. B},
  volume={43},
  number={20},
  pages={202001},
  year={2010},
  url = {https://iopscience.iop.org/article/10.1088/0953-4075/43/20/202001/pdf}
}

@article{Tang_2018,
  title={Determination of static dipole polarizabilities of Yb atom},
  author={Tang, Zhi-Ming and Yu, Yan-Mei and Dong, Chen-Zhong},
  journal={Chinese Physics B},
  volume={27},
  number={6},
  pages={063101},
  year={2018},
  publisher={Chinese Physical Society and IOP Publishing Ltd},
  url = {https://iopscience.iop.org/article/10.1088/1674-1056/27/6/063101}
}

@article{Martin_2013,
	title={Quantum metrology and many-body physics: pushing the frontier of the optical lattice clock},
	author={Martin, Michael J},
	year={2013},
	journal = {Ph.D. Thesis, JILA},
	url = {https://jila-pfc.colorado.edu/bibcite/reference/3282}
}

@article{Grunzweig_2010,
	title = {Near-deterministic preparation of a single atom in an optical microtrap},
	volume = {6},
	issn = {1745-2481},
	url = {https://doi.org/10.1038/nphys1778},
	doi = {10.1038/nphys1778},
	number = {12},
	journal = {Nat. Phys.},
	author = {Grünzweig, T. and Hilliard, A. and McGovern, M. and Andersen, M. F.},
	month = dec,
	year = {2010},
	pages = {951--954},
}

@article{Becher_2018,
  title = {Anisotropic polarizability of erbium atoms},
  author = {Becher, J. H. and Baier, S. and Aikawa, K. and Lepers, M. and Wyart, J.-F. and Dulieu, O. and Ferlaino, F.},
  journal = {Phys. Rev. A},
  volume = {97},
  issue = {1},
  pages = {012509},
  numpages = {7},
  year = {2018},
  month = {Jan},
  publisher = {American Physical Society},
  doi = {10.1103/PhysRevA.97.012509},
  url = {https://link.aps.org/doi/10.1103/PhysRevA.97.012509}
}

@article{Dzuba_2010,
doi = {10.1088/0953-4075/43/7/074011},
url = {https://dx.doi.org/10.1088/0953-4075/43/7/074011},
year = {2010},
journal = {J. Phys. B},
month = {mar},
publisher = {},
volume = {43},
number = {7},
pages = {074011},
author = {Dzuba, V A and Derevianko, A},
title = {Dynamic polarizabilities and related properties of clock states of the ytterbium atom},
}

@article{Huie_2023,
  title = {Repetitive Readout and Real-Time Control of Nuclear Spin Qubits in ${}^{171}\mathrm{Yb}$ Atoms},
  author = {Huie, William and Li, Lintao and Chen, Neville and Hu, Xiye and Jia, Zhubing and Sun, Won Kyu Calvin and Covey, Jacob P.},
  journal = {PRX Quantum},
  volume = {4},
  issue = {3},
  pages = {030337},
  numpages = {28},
  year = {2023},
  month = {Sep},
  publisher = {American Physical Society},
  doi = {10.1103/PRXQuantum.4.030337},
  url = {https://link.aps.org/doi/10.1103/PRXQuantum.4.030337}
}

@article{Peper_2025,
  title = {Spectroscopy and Modeling of $^{171}\mathrm{Yb}$ Rydberg States for High-Fidelity Two-Qubit Gates},
  author = {Peper, Michael and Li, Yiyi and Knapp, Daniel Y. and Bileska, Mila and Ma, Shuo and Liu, Genyue and Peng, Pai and Zhang, Bichen and Horvath, Sebastian P. and Burgers, Alex P. and Thompson, Jeff D.},
  journal = {Phys. Rev. X},
  volume = {15},
  issue = {1},
  pages = {011009},
  numpages = {30},
  year = {2025},
  month = {Jan},
  publisher = {American Physical Society},
  doi = {10.1103/PhysRevX.15.011009},
  url = {https://link.aps.org/doi/10.1103/PhysRevX.15.011009}
}

@article{Baumann_1985,
	doi = {10.1088/0022-3700/18/17/001},
	url = {https://dx.doi.org/10.1088/0022-3700/18/17/001},
	year = {1985},
	month = {sep},
	publisher = {},
	volume = {18},
	number = {17},
	pages = {L601},
	author = {M Baumann and M Braun and A Gaiser and H Liening},
	title = {Radiative lifetimes and g\textsubscript{J} factors of low-lying even-parity levels in the {Y}b {I} spectrum},
	journal = {J. Phys. B},
}

@article{Karacoban_2011,
	title={Energies, {L}and{\'e} factors, and lifetimes for some excited levels of neutral ytterbium ({Z}= 70)},
	author={Kara{\c{c}}oban, Bet{\"u}l and {\"O}zdemir, L},
	journal={Acta Physica Polonica A},
	volume={119},
	number={3},
	pages={342--353},
	year={2011},
	publisher={Polska Akademia Nauk. Instytut Fizyki PAN},
	url = {chrome-extension://efaidnbmnnnibpcajpcglclefindmkaj/http://przyrbwn.icm.edu.pl/APP/PDF/119/a119z3p11.pdf}
}

@article{Norcia_2024,
  title = {Iterative Assembly of ${}^{171}\mathrm{Yb}$ Atom Arrays with Cavity-Enhanced Optical Lattices},
  author = {Norcia, M. A. and Kim, H. and Cairncross, W. B. and Stone, M. and Ryou, A. and Jaffe, M. and Brown, M. O. and Barnes, K. and Battaglino, P. and Bohdanowicz, T. C. and others},
  journal = {PRX Quantum},
  volume = {5},
  issue = {3},
  pages = {030316},
  numpages = {13},
  year = {2024},
  month = {Jul},
  publisher = {American Physical Society},
  doi = {10.1103/PRXQuantum.5.030316},
  url = {https://link.aps.org/doi/10.1103/PRXQuantum.5.030316}
}

@article{Yokoyama_2026,
  title={Minimally Destructive Fast Imaging of Single Atoms in an Optical Tweezer Array with Coherent Excitation},
  author={Yokoyama, Rei and Kashimoto, Takumi and Shibata, Kosuke and Kawamura, Yuki and Kusano, Toshi and Yeh, Chih-Han and Asano, Reiji and Nakamura, Yuma and Takano, Tetsushi and Takasu, Yosuke and others},
  journal={arXiv preprint arXiv:2605.24175},
  year={2026},
  url = {https://arxiv.org/abs/2605.24175}
}

@article{Journeaux_2026,
  title = {Determination of the ground-state polarizability of $^{162}\mathrm{Dy}$ near 530 nm},
  author = {Journeaux, Alexandre and Lecomte, Maxime and Veschambre, Julie and Lepers, Maxence and Dalibard, Jean and Lopes, Raphael},
  journal = {Phys. Rev. A},
  volume = {114},
  issue = {2},
  pages = {023305},
  numpages = {6},
  year = {2026},
  month = {Aug},
  publisher = {American Physical Society},
  doi = {10.1103/4xl7-c46p},
  url = {https://link.aps.org/doi/10.1103/4xl7-c46p}
}

@article{Ravensbergen_2018,
  title = {Accurate Determination of the Dynamical Polarizability of Dysprosium},
  author = {Ravensbergen, C. and Corre, V. and Soave, E. and Kreyer, M. and Tzanova, S. and Kirilov, E. and Grimm, R.},
  journal = {Phys. Rev. Lett.},
  volume = {120},
  issue = {22},
  pages = {223001},
  numpages = {6},
  year = {2018},
  month = {May},
  publisher = {American Physical Society},
  doi = {10.1103/PhysRevLett.120.223001},
  url = {https://link.aps.org/doi/10.1103/PhysRevLett.120.223001}
}

@article{GonzalezCuadra_2023,
  title={Fermionic quantum processing with programmable neutral atom arrays},
  author={Gonz{\'a}lez-Cuadra, Daniel and Bluvstein, Dolev and Kalinowski, Marcin and Kaubruegger, Raphael and Maskara, Nishad and Naldesi, Piero and Zache, Torsten V and Kaufman, Adam M and Lukin, Mikhail D and Pichler, Hannes and others},
  journal={Proc. Natl. Acad. Sci.},
  volume={120},
  pages={35},
  year={2023},
  publisher={National Academy of Sciences},
  url = {https://www.pnas.org/doi/10.1073/pnas.2304294120}
}

@article{Krondorfer_2026,
  title={All-optical universal control of nuclear-spin qudits in trapped neutral atoms},
  author={Krondorfer, Johannes K and Diez, Matthias and Kruckenhauser, Andreas and Hauser, Andreas W},
  journal={Quant. Sci. Technol.},
  volume={11},
  number={4},
  pages={045042},
  year={2026},
  publisher={IOP Publishing},
  url = {https://iopscience.iop.org/article/10.1088/2058-9565/ae9e6b}
}

@article{Weitenberg_2011,
  title={Single-spin addressing in an atomic Mott insulator},
  author={Weitenberg, Christof and Endres, Manuel and Sherson, Jacob F and Cheneau, Marc and Schau{\ss}, Peter and Fukuhara, Takeshi and Bloch, Immanuel and Kuhr, Stefan},
  journal={Nature},
  volume={471},
  number={7338},
  pages={319--324},
  year={2011},
  publisher={Nature Publishing Group UK London},
  url = {https://www.nature.com/articles/nature09827}
}

@article{Takasu_2004,
  title = {Photoassociation Spectroscopy of Laser-Cooled Ytterbium Atoms},
  author = {Takasu, Y. and Komori, K. and Honda, K. and Kumakura, M. and Yabuzaki, T. and Takahashi, Y.},
  journal = {Phys. Rev. Lett.},
  volume = {93},
  issue = {12},
  pages = {123202},
  numpages = {4},
  year = {2004},
  month = {Sep},
  publisher = {American Physical Society},
  doi = {10.1103/PhysRevLett.93.123202},
  url = {https://link.aps.org/doi/10.1103/PhysRevLett.93.123202}
}

@article{Beloy_2012,
  title = {Determination of the $5d6s$ ${}^{3}\phantom{\rule{-0.16em}{0ex}}{D}_{1}$ state lifetime and blackbody-radiation clock shift in Yb},
  author = {Beloy, K. and Sherman, J. A. and Lemke, N. D. and Hinkley, N. and Oates, C. W. and Ludlow, A. D.},
  journal = {Phys. Rev. A},
  volume = {86},
  issue = {5},
  pages = {051404(R)},
  numpages = {5},
  year = {2012},
  month = {Nov},
  publisher = {American Physical Society},
  doi = {10.1103/PhysRevA.86.051404},
  url = {https://link.aps.org/doi/10.1103/PhysRevA.86.051404}
}

@article{Bowers_1996,
  title = {Experimental investigation of excited-state lifetimes in atomic ytterbium},
  author = {Bowers, C. J. and Budker, D. and Commins, E. D. and DeMille, D. and Freedman, S. J. and Nguyen, A.-T. and Shang, S.-Q. and Zolotorev, M.},
  journal = {Phys. Rev. A},
  volume = {53},
  issue = {5},
  pages = {3103--3109},
  numpages = {0},
  year = {1996},
  month = {May},
  publisher = {American Physical Society},
  doi = {10.1103/PhysRevA.53.3103},
  url = {https://link.aps.org/doi/10.1103/PhysRevA.53.3103}
}

@article{KanaszNagy_2018,
  title = {Exploring the anisotropic Kondo model in and out of equilibrium with alkaline-earth atoms},
  author = {Kan{\'a}sz-Nagy, M{\'a}rton and Ashida, Yuto and Shi, Tao and Moca, C{\ifmmode \u{a}\else \u{a}\fi{}}t{\ifmmode \u{a}\else \u{a}\fi{}}lin Pa{\ifmmode \mbox{\c{s}}\else \c{s}\fi{}}cu and Ikeda, Tatsuhiko N. and F{\"o}lling, Simon and Cirac, J. Ignacio and Zar{\'a}nd, Gergely and Demler, Eugene A.},
  journal = {Phys. Rev. B},
  volume = {97},
  issue = {15},
  pages = {155156},
  numpages = {20},
  year = {2018},
  month = {Apr},
  publisher = {American Physical Society},
  doi = {10.1103/PhysRevB.97.155156},
  url = {https://link.aps.org/doi/10.1103/PhysRevB.97.155156}
}

@article{Ono_2021,
  title = {Observation of spin-exchange dynamics between itinerant and localized $^{171}\mathrm{Yb}$ atoms},
  author = {Ono, Koki and Amano, Yoshiki and Higomoto, Toshiya and Saito, Yugo and Takahashi, Yoshiro},
  journal = {Phys. Rev. A},
  volume = {103},
  issue = {4},
  pages = {L041303},
  numpages = {5},
  year = {2021},
  month = {Apr},
  publisher = {American Physical Society},
  doi = {10.1103/PhysRevA.103.L041303},
  url = {https://link.aps.org/doi/10.1103/PhysRevA.103.L041303}
}

@article{Fukuhara_2013,
	author = {Fukuhara, Takeshi and Kantian, Adrian and Endres, Manuel and Cheneau, Marc and Schau{\ss}, Peter and Hild, Sebastian and Bellem, David and Schollw{\"o}ck, Ulrich and Giamarchi, Thierry and Gross, Christian and Bloch, Immanuel and Kuhr, Stefan},
	doi = {10.1038/nphys2561},
	journal = {Nat. Phys.},
	number = {4},
	pages = {235--241},
	title = {Quantum dynamics of a mobile spin impurity},
	url = {https://doi.org/10.1038/nphys2561},
	volume = {9},
	year = {2013}
}

@article{Surace_2023,
  title = {Ab Initio Derivation of Lattice-Gauge-Theory Dynamics for Cold Gases in Optical Lattices},
  author = {Surace, Federica Maria and Fromholz, Pierre and Darkwah Oppong, Nelson and Dalmonte, Marcello and Aidelsburger, Monika},
  journal = {PRX Quantum},
  volume = {4},
  issue = {2},
  pages = {020330},
  numpages = {18},
  year = {2023},
  month = {May},
  publisher = {American Physical Society},
  doi = {10.1103/PRXQuantum.4.020330},
  url = {https://link.aps.org/doi/10.1103/PRXQuantum.4.020330}
}

@article{Surace_2024,
  doi = {10.22331/q-2024-05-23-1359},
  url = {https://doi.org/10.22331/q-2024-05-23-1359},
  title = {Scalable, ab initio protocol for quantum simulating {SU}({$N$}){$\times$}U(1) {L}attice {G}auge {T}heories},
  author = {Surace, Federica Maria and Fromholz, Pierre and Scazza, Francesco and Dalmonte, Marcello},
  journal = {{Quantum}},
  publisher = {{Verein zur F{\"{o}}rderung des Open Access Publizierens in den Quantenwissenschaften}},
  volume = {8},
  pages = {1359},
  month = may,
  year = {2024}
}

@article{Nemitz_2016,
	author = {Nemitz, Nils and Ohkubo, Takuya and Takamoto, Masao and Ushijima, Ichiro and Das, Manoj and Ohmae, Noriaki and Katori, Hidetoshi},
	journal = {Nature Photonics},
	number = {4},
	pages = {258--261},
	title = {Frequency ratio of Yb and Sr clocks with $5\times 10^{-17}$ uncertainty at 150 seconds averaging time},
	volume = {10},
	year = {2016}
}

@article{Katori_2003,
  title = {Ultrastable Optical Clock with Neutral Atoms in an Engineered Light Shift Trap},
  author = {Katori, Hidetoshi and Takamoto, Masao and Pal'chikov, V. G. and Ovsiannikov, V. D.},
  journal = {Phys. Rev. Lett.},
  volume = {91},
  issue = {17},
  pages = {173005},
  numpages = {4},
  year = {2003},
  month = {Oct},
  publisher = {American Physical Society},
  doi = {10.1103/PhysRevLett.91.173005},
  url = {https://link.aps.org/doi/10.1103/PhysRevLett.91.173005}
}

@article{Urech_2022,
  title = {Narrow-line imaging of single strontium atoms in shallow optical tweezers},
  author = {Urech, Alexander and Knottnerus, Ivo H. A. and Spreeuw, Robert J. C. and Schreck, Florian},
  journal = {Phys. Rev. Res.},
  volume = {4},
  issue = {2},
  pages = {023245},
  numpages = {11},
  year = {2022},
  month = {Jun},
  publisher = {American Physical Society},
  doi = {10.1103/PhysRevResearch.4.023245},
  url = {https://link.aps.org/doi/10.1103/PhysRevResearch.4.023245}
}

@article{Chen_2022,
	author = {Chen, Chun-Chia and Gonz{\'a}lez Escudero, Rodrigo and Min{\'a}{\v r}, Ji{\v r}{\'\i} and Pasquiou, Benjamin and Bennetts, Shayne and Schreck, Florian},
	journal = {Nature},
	number = {7915},
	pages = {683--687},
	title = {Continuous Bose--Einstein condensation},
	volume = {606},
	year = {2022}, 
    url = {https://www.nature.com/articles/s41586-022-04731-z}
    }

@article{Sonderhouse_2020,
	author = {Sonderhouse, Lindsay and Sanner, Christian and Hutson, Ross B. and Goban, Akihisa and Bilitewski, Thomas and Yan, Lingfeng and Milner, William R. and Rey, Ana M. and Ye, Jun},
	journal = {Nature Physics},
	number = {12},
	pages = {1216--1221},
	title = {Thermodynamics of a deeply degenerate SU(N)-symmetric Fermi gas},
	volume = {16},
	year = {2020},
    url = {https://www.nature.com/articles/s41567-020-0986-6}    
}

@article{Taie_2010,
  title = {Realization of a $\mathrm{SU}(2)\ifmmode\times\else\texttimes\fi{}\mathrm{SU}(6)$ System of Fermions in a Cold Atomic Gas},
  author = {Taie, Shintaro and Takasu, Yosuke and Sugawa, Seiji and Yamazaki, Rekishu and Tsujimoto, Takuya and Murakami, Ryo and Takahashi, Yoshiro},
  journal = {Phys. Rev. Lett.},
  volume = {105},
  issue = {19},
  pages = {190401},
  numpages = {4},
  year = {2010},
  month = {Nov},
  publisher = {American Physical Society},
  doi = {10.1103/PhysRevLett.105.190401},
  url = {https://link.aps.org/doi/10.1103/PhysRevLett.105.190401}
}

@article{Pasqualetti_2024,
  title = {Equation of State and Thermometry of the 2D $\mathrm{SU}(N)$ Fermi-Hubbard Model},
  author = {Pasqualetti, G. and Bettermann, O. and Darkwah Oppong, N. and Ibarra-Garc\'{\i}a-Padilla, E. and Dasgupta, S. and Scalettar, R. T. and Hazzard, K. R. A. and Bloch, I. and F\"olling, S.},
  journal = {Phys. Rev. Lett.},
  volume = {132},
  issue = {8},
  pages = {083401},
  numpages = {8},
  year = {2024},
  month = {Feb},
  publisher = {American Physical Society},
  doi = {10.1103/PhysRevLett.132.083401},
  url = {https://link.aps.org/doi/10.1103/PhysRevLett.132.083401}
}

@article{Taie_2016,
	author = {Taie, Shintaro and Yamazaki, Rekishu and Sugawa, Seiji and Takahashi, Yoshiro},
	journal = {Nature Physics},
	number = {11},
	pages = {825--830},
	title = {An SU(6) Mott insulator of an atomic Fermi gas realized by large-spin Pomeranchuk cooling},
	volume = {8},
	year = {2012}, 
    url = {https://www.nature.com/articles/nphys2430}
}

@article{Taie_2022,
	author = {Taie, Shintaro and Ibarra-Garc{\'\i}a-Padilla, Eduardo and Nishizawa, Naoki and Takasu, Yosuke and Kuno, Yoshihito and Wei, Hao-Tian and Scalettar, Richard T. and Hazzard, Kaden R. A. and Takahashi, Yoshiro},
	journal = {Nature Physics},
	number = {11},
	pages = {1356--1361},
	title = {Observation of antiferromagnetic correlations in an ultracold SU(N) Hubbard model},
	volume = {18},
	year = {2022}, 
    url = {https://www.nature.com/articles/s41567-022-01725-6}}

@article{Pagano_2014,
	author = {Pagano, Guido and Mancini, Marco and Cappellini, Giacomo and Lombardi, Pietro and Sch{\"a}fer, Florian and Hu, Hui and Liu, Xia-Ji and Catani, Jacopo and Sias, Carlo and Inguscio, Massimo and Fallani, Leonardo},
	journal = {Nature Physics},
	number = {3},
	pages = {198--201},
	title = {A one-dimensional liquid of fermions with tunable spin},
	volume = {10},
	year = {2014},
    url = {https://www.nature.com/articles/nphys2878}}

@article{Holzl_2023,
  title = {Motional ground-state cooling of single atoms in state-dependent optical tweezers},
  author = {H{\"o}lzl, C. and G{\"o}tzelmann, A. and Wirth, M. and Safronova, M. S. and Weber, S. and Meinert, F.},
  journal = {Phys. Rev. Res.},
  volume = {5},
  issue = {3},
  pages = {033093},
  numpages = {10},
  year = {2023},
  month = {Aug},
  publisher = {American Physical Society},
  doi = {10.1103/PhysRevResearch.5.033093},
  url = {https://link.aps.org/doi/10.1103/PhysRevResearch.5.033093}
}
\end{document}